\documentclass{llncs}
\usepackage{graphicx,amsmath,amssymb,hyperref,cleveref}
\usepackage{mathtools}
\usepackage{amsmath}
\usepackage{cleveref}
\usepackage{todonotes}
\usepackage{tikz}
\usetikzlibrary{decorations.markings,arrows.meta,positioning}
\hypersetup{hidelinks}
\definecolor{silvernode}{RGB}{211,211,211}
\definecolor{tannode}{RGB}{165,42,42}

\newcommand{\vc}{\textsc{Vertex Cover}\xspace}

\newcommand{\ewvc}{\textsc{Exact Weight Vertex Cover}\xspace}

\newcommand{\ewfvs}{\textsc{Exact Weight Feedback Vertex Set}\xspace}

\newcommand{\dewfvs}{\textsc{Disjoint Exact Weight Feedback Vertex Set}\xspace}

\newcommand{\df}{DEWFVS\xspace}

\newcommand{\ad}{ADEWFVS\xspace}

\newcommand{\af}{AEWFVS\xspace}

\newcommand{\aewfvs}{\textsc{Annotated Exact Weight Feedback Vertex Set}\xspace}

\newcommand{\ewdhs}{\textsc{Exact Weight $d$-Hitting Set}\xspace}

\newcommand{\twvc}{{\tt treewidth\text{-}VC}\xspace}
\newcommand{\no}{\texttt{No}\xspace}
\newcommand{\yes}{\texttt{Yes}\xspace}

\newcommand{\fpt}{\textsf{FPT}\xspace}

\newcommand{\Oh}{{\mathcal{O}}}
\newcommand{\F}{{\mathcal{F}}}

\newtheorem{red}{Reduction}
\newtheorem{redrule}{Reduction Rule}
\crefname{redrule}{Reduction Rule}{Reduction Rules}
\newtheorem{branchvc}{Branching Rule (VC)}
\newtheorem{branch}{Branching Rule}
\crefname{branch}{Branching Rule}{Branching Rules}
\usepackage[boxed,vlined,linesnumbered, ruled]{algorithm2e}
\SetKwInput{KwInput}{Input}
\SetKwInput{KwOutput}{Output}
\SetKwInput{KwInvariant}{Invariant}
\SetKwInput{KwGV}{Global Variable}
\DontPrintSemicolon
\SetKwFor{ForEach}{for each}{do}{end for}

\usepackage[most]{tcolorbox}

\usepackage{orcidlink}

\usepackage{microtype}
\usepackage{cite}

\begin{document}

\title{Parameterized Algorithms for Obstruction Hitting with Exact Weight Constraint}
\titlerunning{Obstruction Hitting with Exact Weight Constraint}

\author{Madhumita Kundu\inst{1}\orcidlink{0000-0002-8562-946X} \and
Soumi Nandi\inst{2}\orcidlink{0000-0002-1000-991X} \and
Ashutosh Rai\inst{3}\orcidlink{0000-0003-2429-750X} \and
Sahiba\inst{3}\orcidlink{0009-0009-7271-2406}
\thanks{Corresponding author.}\and
Saket Saurabh \inst{2,4}\orcidlink{0000-0001-7847-6402} \and
Roopam Saxena\inst{2}\orcidlink{0009-0003-7909-1098}}

\authorrunning{M. Kundu et al.}
\institute{
Ben-Gurion University of the Negev, Be’er Sheva, Israel\\
\email{madhumit@post.bgu.ac.il}
\and
The Institute of Mathematical Sciences, Chennai, India\\
\email{nandisoumi1@gmail.com, saket@imsc.res.in, roopam.saxena.cse@gmail.com}
\and
Department of Mathematics, IIT Delhi, New Delhi, India\\
\email{ashutosh.rai@iitd.ac.in, sahiba29987@gmail.com}
\and
University of Bergen, Bergen, Norway
}
\maketitle
\begin{abstract}
Many central problems in parameterized algorithms ask for a small set that hits prescribed combinatorial obstructions. Canonical examples include \textsc{Vertex Cover}, \textsc{$d$-Hitting Set}, \textsc{Feedback Vertex Set}, and \textsc{Odd Cycle Transversal}. We study the \emph{exact weight} variants of these problems: each vertex (or element) has a positive integer weight, and the objective is to find a feasible solution of size at most $k$ with total weight exactly $W$.

The equality requirement changes the algorithmic behavior of these problems. Standard reduction and branching rules may discard structurally unnecessary vertices or retain only a lighter alternative among several choices. Such operations are safe in the unweighted or minimum-weight setting but may eliminate every solution of weight exactly $W$. Consequently, known FPT algorithms for the corresponding unweighted and minimum-weight problems do not directly extend to the exact weight setting. On the other hand, if arbitrary binary-encoded weights are allowed, then all the problems considered are $\mathrm{W}[1]$-hard parameterized by $k$, even on trivial instances, via reductions from \textsc{$k$-Subset Sum}. We therefore focus on the natural regime $W\leq n^{\mathcal{O}(1)}$, which excludes this direct numerical obstruction while retaining the algorithmic challenges created by the exact weight constraint.

We give deterministic algorithms for \textsc{Exact Weight Vertex Cover} and \textsc{Exact Weight $d$-Hitting Set} running in time $\mathcal{O}^\star(1.46558^k)$ and $\mathcal{O}^\star((d-2+1.46558)^k)$, respectively. For \textsc{Exact Weight Feedback Vertex Set}, we obtain a deterministic algorithm running in time $\mathcal{O}^\star(17^k)$ and a randomized algorithm with constant success probability running in time $\mathcal{O}^\star(8^k)$. Finally, we give an FPT algorithm for \textsc{Exact Weight $s$--$t$ Vertex Cut} running in time $\mathcal{O}^\star\left(2^{\mathcal{O}(k^4\log k)}\right)$, and use it to solve \textsc{Exact Weight Odd Cycle Transversal} within the same running time. Our algorithms adapt branching, iterative compression, dynamic programming, and flow augmentation to preserve exact weight feasibility.
\end{abstract}

\section{Introduction}
A large body of work in parameterized complexity studies \emph{graph modification}, particularly vertex deletion to structured graph classes. Let $\Pi$ be a graph family closed under a natural containment relation (e.g.\ hereditary or minor-closed). In \textsc{$\Pi$-Vertex Deletion}, given $G$ and $k$, we ask whether there is $X\subseteq V(G)$ with $|X|\le k$ such that $G-X\in\Pi$. This framework captures canonical problems such as \textsc{Vertex Cover}, \textsc{Feedback Vertex Set}, and \textsc{Odd Cycle Transversal} and has been extensively studied~\cite{DBLP:journals/jair/BeckerBG00,DBLP:journals/talg/CaoM15,DBLP:journals/algorithmica/CaoM16,DBLP:books/sp/CyganFKLMPPS15,DBLP:conf/focs/FominLMS12,DBLP:conf/stacs/0001N24,DBLP:journals/talg/LiN22,DBLP:journals/talg/LokshtanovNRRS14,DBLP:journals/theoretics/MorelleSST24,DBLP:journals/jda/NiedermeierR03}.

Most classical algorithmic tools were developed for the unweighted setting, while weighted variants often require additional techniques. A representative example is \textsc{Bi-objective $s$--$t$ Cut}~\cite{DBLP:journals/talg/KimKPW24}, which asks for an $s$--$t$ cut of size at most $k$ and weight at most $W$. Kim, Kratsch, Pilipczuk, and Wahlström introduced \emph{flow augmentation}~\cite{directed_flow_aug}, which augments the graph so that, for each fixed inclusion-wise minimal $s$--$t$ arc cut $Z$ of size
at most $k$, the probability that $Z$ becomes a minimum-cardinality
cut in the augmented graph is at least $2^{-\Oh(k^4\log k)}$. This yields randomized FPT algorithms for weighted cut problems, with directed variants also applying to problems such as \textsc{Weighted $s$--$t$ Cut} and \textsc{Weighted Directed Feedback Vertex Set}~\cite{directed_flow_aug,DBLP:journals/siamcomp/KimKPW25,DBLP:journals/csr/KratschPSW26}.
\smallskip
\noindent

{\bf Exact weight variant of \textsc{$\Pi$-Deletion}.}
We study the exact weight formulation: a deletion set of size at most $k$ and total weight exactly $W$.

\begin{tcolorbox}[
enhanced,
title={\color{black}{\textsc{Exact Weight $\Pi$-Deletion}}},
colback=white,
boxrule=0.5pt,
attach boxed title to top left={xshift=2.2mm, yshift*=-2.5mm},
boxed title style={
size=small,
frame hidden,
colback=white,
boxsep=1pt
},
top=1mm
]
\textbf{Input:} A graph $G$, a weight function $w:V(G) \rightarrow\mathbb{N}$, and $k,\ W\in\mathbb{N}$.\\
\textbf{Parameter:} $k$.\\
\textbf{Question:} Does there exist $S\subseteq V(G)$ such that $|S|\le k$, $w(S)=W$, and $G-S\in\Pi$?
\end{tcolorbox}

At a conceptual level, the ``at most'' (min-weight) and ``exact'' formulations behave differently: techniques based on monotonicity, such as choosing lighter alternatives or dominance pruning, need not preserve feasibility under an equality constraint. Likewise, standard reduction rules may eliminate all solutions of exact weight $W$. Thus, FPT algorithms for unweighted or min-weight variants do not directly extend to the exact weight setting.

\smallskip
\noindent

{\bf Motivation.}
Our motivation comes from a long line of work on ``exact'' feasibility problems, where one seeks a combinatorial object satisfying a structural constraint together with an equality constraint such as ``total weight equals $W$''. A classic example is \textsc{Exact Matching}, where, given a graph with a distinguished set of red edges and an integer $k$, the goal is to find a perfect matching containing exactly $k$ red edges. Its study led to influential algebraic techniques based on the Tutte matrix~\cite{DBLP:conf/fct/Lovasz79,DBLP:journals/combinatorica/MulmuleyVV87}. Exact weight feasibility has also been studied for representable matroids~\cite{DBLP:journals/jal/CameriniGM92}, with recent work giving parameterized algorithms for exact matroid feasibility~\cite{DBLP:conf/focs/EisenbrandRW24}. At the same time, negative results in the general oracle model~\cite{DBLP:conf/icalp/AradKS24} show that exact weight constraints can fundamentally limit the applicability of standard techniques, motivating new parameterized approaches.

\subsection*{Our Results and Methods}
We study \textsc{Exact Weight $\Pi$ Deletion} for three intensively studied graph classes: edgeless graphs, forests, and bipartite graphs, corresponding to \textsc{Exact Weight Vertex Cover}, \textsc{Exact Weight Feedback Vertex Set}, and \textsc{Exact Weight Odd Cycle Transversal}. We also study \textsc{Exact Weight $d$-Hitting Set}, a hypergraph generalization of \textsc{Exact Weight Vertex Cover}.

\smallskip
\noindent
{\bf Why we assume polynomially bounded $W$.}
If the target weight $W$ is arbitrarily large (with weights encoded in binary), the exact weight variants are $\mathrm{W}[1]$-hard even on trivial graph structures; see Appendix~\ref{app:whypolyW}. Our algorithms run in time $f(k)(W+1)^2 N^{\Oh(1)}$, where $f$ is computable, and $N$ is the binary input length. For \textsc{Exact Weight Feedback Vertex Set}, a single factor of $W+1$ suffices. Thus, when $W \leq \operatorname{poly}(n)$, the weight dependence is polynomial in $N$ and is absorbed in the $\cal O^\star$ notation used in the FPT bounds below.

We begin with \textsc{Exact Weight Vertex Cover}, which serves as a warm-up and a subroutine later.

\begin{theorem}[$\dagger$]\footnote{Results marked with $\dagger$ are proved in the appendices.}
\label{thm:ewvc}
\textsc{Exact Weight Vertex Cover} admits a deterministic algorithm running in time
$\mathcal{O}^\star(1.46558^k)$.
\end{theorem}

We prove Theorem~\ref{thm:ewvc} by branching on vertices of degree at least $3$. Once the maximum degree is at most $2$, the graph has treewidth at most $2$. We solve the remaining instance by a standard treewidth-based Vertex Cover dynamic program augmented with an exact-weight coordinate, in time $2^{\mathrm{tw}}(W+1)^2N^{\Oh(1)}$. Branching improves the parameter dependence over the direct treewidth-based approach, since any graph with a vertex cover of size at most $k$ has treewidth at most $k$. We combine Theorem~\ref{thm:ewvc} with compression to obtain our next result.

\begin{theorem}[$\dagger$]
\label{thm:ewdhs}
For $d\ge 2$, \textsc{Exact Weight $d$-Hitting Set} admits a deterministic algorithm running in time
$\mathcal{O}^\star((d-2+1.46558)^k)$.
\end{theorem}

Next we move to the case where $\Pi$ corresponds to deleting to forests,
i.e.\ \textsc{Exact Weight Feedback Vertex Set}. Here we give two algorithms: a deterministic one and a
randomized one with constant success probability.

\begin{theorem}
\label{thm:ewfvs}
\textsc{Exact Weight Feedback Vertex Set} admits a deterministic algorithm running in time
$\mathcal{O}^\star(17^k)$, and a randomized algorithm with constant success probability running in time
$\mathcal{O}^\star(8^k)$.
\end{theorem}

\paragraph{Deterministic algorithm (overview).}
We first compute an unweighted feedback vertex set $Z$ of size at most
$k$ and guess which vertices of $Z$ belong to an exact-weight solution.
After deleting the guessed solution vertices and updating the cardinality
and weight budgets, the remaining vertices of $Z$ form a feedback vertex
set $X$ that must be avoided by the residual solution. This gives a
disjoint instance.

We handle the exact-weight constraint through
\textsc{Annotated Disjoint Exact-Weight FVS}. Each current vertex $v$
represents a disjoint list $L(v)\subseteq U$ of original vertices.
Selecting $v$ requires the final solution to hit $L(v)$, while forbidding
$v$ adds $v$ to $X$.
At a leaf of the branching search tree, a Subset-Sum-type
dynamic program processes the elements of $U$ sequentially,
with the elements of each required set appearing consecutively,
and selects at most $k$ vertices of total weight exactly $W$
while satisfying all such requirements. This gives running times $\mathcal{O}^\star(16^k)$ for the
disjoint problem and $\mathcal{O}^\star(17^k)$ overall.

\paragraph{Randomized algorithm (overview).}
The randomized algorithm uses the same fixed universe and list
representation. After exhaustively deleting vertices of degree at most
one and suppressing adjacent degree-two vertices, it samples an edge
uniformly at random, counting parallel copies separately, and then samples
one of its endpoints $u$. It deletes $u$ and records $L(u)$ as a required
set. A structural counting argument shows that the sampled endpoint
belongs to a fixed structural solution with probability at least $1/8$.
Conditioned on this event, the updated annotated instance remains a
\yes-instance. Since the required sets are pairwise disjoint, at most $k$
successful sampling steps are needed. Thus, one run succeeds with
probability at least $8^{-k}$, and $8^k$ independent repetitions give
constant success probability. The detailed algorithm and its
analysis are given in Appendix~\ref{app:randomewfvs}.

\begin{theorem}[$\dagger$]\label{thm:ewoctr}
\textsc{Exact Weight Odd Cycle Transversal} admits an FPT algorithm running in time
$\mathcal{O}^\star{(2^{\Oh(k^4\log k)}})$.
\end{theorem}

Our algorithm for \textsc{Exact Weight $s$--$t$ Cut} combines flow
augmentation~\cite{directed_flow_aug} with the flow-path dynamic programming framework
of Banik et al.~\cite{DBLP:conf/esa/BanikFG0J024}.

\begin{theorem}\label{thm:ewstcut}
\textsc{Exact Weight $s$--$t$ Cut} admits an FPT algorithm running in
time
\[
    \Oh^\star\!\left(2^{\Oh(k^4\log k)}\right).
\]
\end{theorem}

\paragraph{Proof idea (overview).}
A feasible exact-weight cut need not be inclusion-minimal. We therefore
write a hypothetical solution as the union of a minimal cut $C_{\min}$
and additional vertices used only to attain the required weight. A
separating family allows us to isolate $C_{\min}$ from these additional
vertices. We enumerate its cardinality and weight, solve the remaining
choice by bounded-cardinality Subset Sum, and search for
$C_{\min}$ inside the designated set.

For the latter task, we first transform vertex cuts into directed arc
cuts, protecting the arcs corresponding to original edges by $k+1$
parallel copies. Flow augmentation makes the unknown minimal cut a
minimum cut in an augmented graph. We then transform the arc-cut
instance back into a constrained minimum vertex-cut instance and use its flow paths to construct an auxiliary symmetric digraph
on which we run the dynamic program. The exact-weight coordinate
adds only a polynomial factor because $W$ is polynomially bounded.

For the basic definitions and notation used throughout the paper, see
Appendix~\ref{app:preliminaries}.

\section{A Deterministic \fpt Algorithm for EWFVS}\label{sec:deterministicfvs}

In this section, we will illustrate the deterministic algorithm for \ewfvs. Our algorithm uses the algorithm of Iwata and Kobayashi~\cite{DBLP:journals/algorithmica/IwataK21} to find a feedback vertex set of $G$ of size at most $k$ followed by solving a disjoint version of the problem, as in the case of the standard iterative compression method. We then solve an annotated version of the disjoint problem, which follows a branching framework and employs the same measure as used in the iterative compression-based algorithm for \textsc{Feedback Vertex Set} in \cite{DBLP:books/sp/CyganFKLMPPS15}. We state the result of Iwata and Kobayashi~\cite{DBLP:journals/algorithmica/IwataK21} below.
\begin{theorem}[\cite{DBLP:journals/algorithmica/IwataK21}]
\label{th:unweightedfvsalgo}
    \textsc{Feedback Vertex Set} can be solved in time $\mathcal{O}^\star(3.460^k)$.
\end{theorem}

Now we define the disjoint version of \ewfvs, namely \dewfvs, and in the next lemma, we show how the latter helps to solve the former problem.

\begin{tcolorbox}[
    enhanced,
    title={\color{black}{\textsc{Disjoint Exact Weight Feedback Vertex Set} (\df)}},
    colback=white,
    boxrule=0.5pt,
    attach boxed title to top left={xshift=2.2mm, yshift*=-3.5mm},
    boxed title style={
        size=small,
        frame hidden,
        colback=white,
        boxsep=1pt
    },
    top=1mm
]
    \textbf{Input:} A graph $G$, a weight function $w:V(G)\rightarrow \mathbb{N}$, $k,\ W\in\mathbb{N}$, where $W\in n^{\mathcal{O}(1)}$ and a feedback vertex set $X$ of size at most $k$ of $G$.\\
    \textbf{Parameter:} \(k\).\\
    \textbf{Question:} Does there exist a feedback vertex set $S\subseteq V(G)\setminus X$ of $G$ such that $|S|\le k$ and $w(S)=W$?
\end{tcolorbox}

\begin{lemma}[$\dagger$]
\label{lem:ewfvsiterate}
If there exists an algorithm solving \textsc{Disjoint} \ewfvs in time $\mathcal{O}^\star(16^k)$, then \ewfvs can be solved in $\mathcal{O}^\star(17^k)$ time.
\end{lemma}

To incorporate the exact weight constraint, we introduce an annotated version that separates structural branching from weight selection.
After contracting maximal paths in $G-X$ whose vertices all have degree two in $G$, each resulting vertex
$u \in V(G)\setminus X$ represents a bundle $L(u) \subseteq U$ consisting
of the original vertices on that path, where we set $U=V(G)\setminus X$ in the initial disjoint instance
and keep $U$ fixed throughout the recursion. Selecting $u$ in a solution
corresponds to choosing at least one element of $L(u)$.
During branching, structural commitments are recorded by adding the
corresponding bundle to a family $\mathcal{F}$ of disjoint sets that must
be hit.
The compatibility conditions ensure that the sets $L(u)$ and those in
$\mathcal{F}$ are pairwise disjoint, so each element of $U$ appears in
at most one list or required set.
The weight budget $W$ is not updated during branching. Once all structural decisions are fixed, the problem reduces to selecting a set $S' \subseteq U$ of size at most $k$ and weight exactly $W$ that intersects every required set. Since these sets are disjoint,
the resulting exact weight hitting set instance decomposes into
independent choices and can be solved efficiently.

\paragraph{Extended disjoint instances.}
For the recursive algorithm, we use an extended disjoint instance
    $I_d=(G,w,k,W,X)$,
where $X\subseteq V(G)$, both $G-X$ and $G[X]$ are forests, and no cardinality
bound is imposed on $X$. The restriction $|X|\leq k$ is required only for the
initial instance of \textsc{Disjoint Exact Weight Feedback Vertex Set}.
Allowing arbitrary $X$ in recursive instances is necessary because an
$\texttt{Add}$ operation may move additional vertices into $X$.

To state the problem, we first need to introduce some notation. Let $I_d=(G,w,k,W,X)$ be an extended disjoint instance. Let $U$ be a set, $w':U\rightarrow\mathbb{N}$ be a weight function of $U$, $L:V(G)\setminus X\rightarrow 2^U$ be a function (sometimes referred to as a \emph{list} of a particular vertex), and $\mathcal{F}\subseteq 2^U$. Let $(U,w',L,\mathcal{F})$ be a tuple where $U$, $w'$, $L$ and $\mathcal{F}$ are as defined above. We say that $I_d$ and $(U,w',L,\mathcal{F})$ are \emph{compatible} if the following five conditions are satisfied: \phantomsection\label{prop:one}\label{prop:two}\label{prop:three}\label{prop:four}\label{prop:five}\textbf{i)} $V(G)\setminus X\subseteq U$, \textbf{ii)} $w(v)=w'(v)$ for all $v\in V(G)\setminus X$, \textbf{iii)} $L(u)\cap L(v)=\emptyset$ for all distinct $u,v\in V(G)\setminus X$, \textbf{iv)} $F\cap F'=\emptyset$ for all distinct $F,F'\in\mathcal{F}$, and
        \textbf{v)} $L(u)\cap F=\emptyset$ for all $u\in V(G)\setminus X$ and $F\in \mathcal{F}$.
We now define the problem \textsc{Annotated Disjoint} \ewfvs (\ad) formally.

\begin{tcolorbox}[
    enhanced,
    title={\color{black}{\textsc{Annotated Disjoint Exact Weight Feedback Vertex Set }}},
    colback=white,
    boxrule=0.5pt,
    attach boxed title to top left={xshift=2.2mm, yshift*=-2.5mm},
    boxed title style={
        size=small,
        frame hidden,
        colback=white,
        boxsep=1pt
    },
    top=1mm
]
\textbf{Input:} An extended disjoint instance
$I_d=(G,w,k,W,X)$, a set $U$, a weight function
$w'\colon U\to\mathbb{N}$, a function
$L\colon V(G)\setminus X\to 2^U$, and a family
$\mathcal{F}\subseteq 2^U$ such that
$I_d$ and $(U,w',L,\mathcal{F})$ are compatible.\\
    \textbf{Parameter:} \(k\).\\
	\textbf{Question:} Does there exist a tuple $(S,S')$ such that $S \subseteq V(G)\setminus X$ is a feedback vertex set of $G$, and $S' \subseteq U$ such that $|S'|\le k$, $w'(S')=W$, $S'\cap L(s)\ne \emptyset$ for all $s\in S$, and $S'\cap F\ne \emptyset$ for all $F\in\mathcal{F}$?
\end{tcolorbox}
For an instance $\mathcal{I}=(I_d,U,w',L,\mathcal{F})$ of \ad,
a tuple $(S,S')$ is called a \emph{solution} if
$S \subseteq V(G)\setminus X$ is a feedback vertex set of $G$, and
$S' \subseteq U$ satisfies
$|S'|\le k$, $w'(S')=W$,
$S'\cap L(u)\neq \emptyset$ for all $u\in S$, and
$S'\cap F\neq \emptyset$ for all $F\in\mathcal{F}$.

Let $I_d = (G, w, k, W, X)$ be an instance of \textsc{DEWFVS} with $G[X]$ acyclic.
We run the algorithm for \textsc{ADEWFVS} with the following input:
$I_d$, $U \gets V(G) \setminus X$, weight function $w'$ defined by $w'(v) = w(v)$ for all $v \in U$. For every $v \in V(G) \setminus X$, we set $L(v) = \{v\}$, and we set $\mathcal{F} = \emptyset$. Our algorithm for ADEWFVS is a recursive algorithm, and during every execution of that algorithm, we maintain the invariants that the set $U$ and the weight function $w'$ remain unchanged. We denote the resulting annotated instance by
$I = (I_d, U, w', L, \mathcal{F})$.

\begin{lemma}[$\dagger$]\label{lem:equivalence annotated}
$I_d$ is a \textnormal{\yes} instance of \df if and only if $I$ is a \textnormal{\yes} instance of \ad.
\end{lemma}

We now present the reduction rules used by the algorithm for the instance $I=(I_d,U,w',L,\F)$ of \ad as constructed above. The proofs of the safety of each of the reduction and branching rules can be found in Appendix \ref{app:safeness of red rule ewfvs}.

Throughout this section, let $I = (I_d, U, w', L, \mathcal{F})$ be an instance
of \ad, where $I_d = (G, w, k, W, X)$ is an extended disjoint instance. For \cref{red:degreeone,red:degreetwo,red:cycle}, the resulting
instance will be $I' = (I_d', U, w', L', \mathcal{F}')$; where $\mathcal{F}' = \mathcal{F}$, unless stated otherwise.
\begin{redrule}\label{red:degreeone}
If $v\in V(G)$ has $\deg_G(v)\le 1$, let
$G'=G-v$, $X'=X\setminus\{v\}$, and let $L'$ be the restriction of
$L$ to $V(G')\setminus X'$. Then
$I_d'=(G',w,k,W,X')$.
\end{redrule}
\begin{redrule}\label{red:degreetwo}
Suppose $uv \in E(G - X)$ with $\deg_G(u) = \deg_G(v) = 2$, and let
$N_G(v) = \{u, v'\}$. Let $G'$ be obtained from $G$ by deleting $v$ and adding a new edge
between $u$ and $v'$. If an edge $uv'$ is already present, the new edge
is retained as a parallel edge. Define
$L'(u) = L(u) \cup L(v)$ and $L'(x) = L(x)$ for $x \neq u$. Then $I_d' = (G', w, k, W, X)$.
\end{redrule}
\begin{redrule}\label{red:cycle}
Suppose $u \in V(G) \setminus X$ is such that $G[X \cup \{u\}]$ contains a
cycle. Let $G' = G - u$, let $L'$ be the restriction of $L$ to
$V(G') \setminus X$, and set $\mathcal{F}' = \mathcal{F} \cup \{L(u)\}$.
Then $I_d' = (G', w, k, W, X)$.
\end{redrule}
The following lemma summarizes the structural properties of instances where \cref{red:degreeone,red:degreetwo,red:cycle} are not applicable.
\begin{lemma}\label{lem:rrdone}
Let $(I_d,U,w',L,\mathcal{F})$ be an instance of \ad, where
$I_d=(G,w,k,W,X)$, such that none of
\cref{red:degreeone,red:degreetwo,red:cycle}
are applicable, then
\begin{enumerate}
    \item $\delta(G)\ge 2$,
    \item there is no edge $uv\in E(G-X)$ with
    $\deg_G(u)=\deg_G(v)=2$,
    \item for every $u\in V(G)\setminus X$ and every connected component $C$
of $G[X]$, there is at most one edge between $u$ and $C$.
\end{enumerate}
\end{lemma}
We define two basic operations used to construct branches. Intuitively, the former operation excludes $v$ from the graph
and adds $L(v)$ to $\mathcal{F}$, reflecting the requirement that some vertex from the list of $v$ must be included in the
exact weight feedback vertex set. The latter operation excludes a set $M$ from the feedback vertex
set and, accordingly, moves $M$ into $X$.
\begin{itemize}
\item \texttt{Delete$(I,v)$}, for $v \in V(G)\setminus X$: the instance
$(I_d', U, w', L', \mathcal{F} \cup \{L(v)\})$, where $I_d' = (G - v, w, k, W, X)$
and $L'$ is the restriction of $L$ to $V(G-v)\setminus X$.
\item \texttt{Add$(I,M)$}, for $M \subseteq V(G)\setminus X$: the instance
$(I_d', U, w', L', \mathcal{F})$, where $I_d' = (G, w, k, W, X \cup M)$ and
$L'$ is the restriction of $L$ to $V(G)\setminus(X \cup M)$.
\end{itemize}

\begin{branch}\label{br:degreeatmostone}
Suppose there exists $u \in V(G)\setminus X$ with $\deg_{G-X}(u) \le 1$,
$|N_G(u) \cap X| \ge 2$, and $G[X \cup \{u\}]$ acyclic. We branch into
$\texttt{Delete}(I,u)$ and $\texttt{Add}(I,\{u\})$.
\end{branch}
\begin{branch}\label{br:degreetwoparent}
Suppose there exists $u \in V(G)\setminus X$ with $\deg_{G-X}(u) = 1$ and $\deg_{G-X}(p(u)) = 2$, where $p(u)$ is the unique
neighbor of $u$ in $G-X$. We distinguish the two cases:
\begin{enumerate}
\item $G[X \cup \{u, p(u)\}]$ contains a cycle.\newline We branch into
$\texttt{Delete}(I,u)$ and $\texttt{Delete}(I,p(u))$.
    \item $G[X \cup \{u, p(u)\}]$ is acyclic.
We branch into $\texttt{Delete}(I,u)$, $\texttt{Delete}(I,p(u))$, and
$\texttt{Add}(I,\{u,p(u)\})$.
\end{enumerate}
\end{branch}
Root each component of $G-X$ arbitrarily.
\begin{branch}\label{br:star}
Suppose there exists $u \in V(G)\setminus X$ with $\deg_{G-X}(u) \ge 3$
such that the subtree rooted at $u$ in $G-X$, say $T_u$, is a star with
center $u$, and suppose $u_1 \ne u_2 \in N_{T_u}(u)$. We distinguish the two cases:
\begin{enumerate}
    \item $G[X \cup \{u_1, u_2, u\}]$ contains a cycle.\newline We branch into
$\texttt{Delete}(I,u_1)$, $\texttt{Delete}(I,u_2)$, and $\texttt{Delete}(I,u)$.
\item $G[X \cup \{u_1, u_2, u\}]$ is acyclic. We branch into
$\texttt{Delete}(I,u_1)$, $\texttt{Delete}(I,u_2)$, $\texttt{Delete}(I,u)$,
and $\texttt{Add}(I,\{u_1,u_2,u\})$.
\end{enumerate}
\end{branch}

\begin{lemma}[$\dagger$]\label{lem:emptygraph}
Let $I = (I_d,U,w',L,\mathcal{F})$ be an instance of \ad where
$I_d = (G,w,k,W,X)$ is an extended disjoint instance.
If none of \Cref{red:degreeone,red:degreetwo,red:cycle} and none of
\Cref{br:degreeatmostone,br:degreetwoparent,br:star}
are applicable to $I$, then $I$ satisfies the following properties:
\begin{enumerate}
    \item $V(G)\setminus X = \emptyset$, that is, $G = G[X]$.
    \item $L=\Phi$, where $\Phi$ denotes the function with empty domain.
\end{enumerate}
\end{lemma}
\noindent
\textbf{Algorithm Description.}
Let $I_d=(G,w,k,W,X)$ be an instance of \df.
If $G[X]$ contains a cycle, return \no.
Otherwise, construct an \ad instance
$I=(I_d,U,w',L,\mathcal{F})$ as defined before
\Cref{lem:equivalence annotated}.

To solve the instance $I$ of ADEWFVS, we exhaustively apply \Cref{red:degreeone,red:degreetwo,red:cycle} until none is applicable. If $|\mathcal F|>k$, we return No.
Then, if any of \Cref{br:degreeatmostone,br:degreetwoparent,br:star} is applicable, we apply it and solve
the resulting instances recursively.

By \Cref{lem:emptygraph}, every leaf of the search tree with $|\mathcal F|\le k$ yields an instance of the form $I=(I_d,U,w',\Phi,\mathcal{F})$,
where $I_d=(G[X],w,k,W,X)$, where $\Phi$ represents a function whose domain is empty. Since $V(G)\setminus X=\emptyset$ and $G[X]$ is acyclic, the remaining task is to decide whether there exists a set $S'\subseteq U$ such that $|S'|\le k$, $w'(S')=W$, and $S'\cap F\neq\emptyset$ for every $F\in\mathcal{F}$. If $U=\emptyset$, we return Yes if and only if $W=0$.
Hence, in the following, we assume that $U\neq\emptyset$.

Since the members of $\mathcal{F}$ are pairwise disjoint, the remaining
problem is a disjoint exact-weight hitting-set variant of Subset Sum.
The following lemma is proved in Appendix~\ref{app:lem:hittingsubsetsum}, where we give the states,
recurrences, and correctness proof.

\begin{lemma}
[$\dagger$]\label{lem:hittingsubsetsum}
Let $U$ be a set of size $n$, let
$w'\colon U\to\mathbb{N}$, and let
$\mathcal{F}\subseteq 2^U$ be a family of pairwise disjoint sets.
Given $k,W\in\mathbb{N}$, one can decide in time
$\Oh((n+1)(k+1)(W+1))$ whether there exists $S'\subseteq U$ such that
    $|S'|\leq k,\ w'(S')=W,\ \text{and }
    S'\cap F\neq\emptyset
    \text{ for every }F\in\mathcal{F}.$
\end{lemma}
Since $W$ is polynomially bounded, the leaf computation takes polynomial
time.

\textbf{Running time.}
We analyze the running time using the measure $\mu(I)=k-|\mathcal{F}|+\gamma(G[X])$, where $\gamma(G[X])$ denotes the number of connected components of $G[X]$.
The reduction rules do not increase $\mu$, while every branch decreases
$\mu$ by at least one. Since initially
$\mu(I)\leq k+|X|\leq 2k$, and every branching rule has at most four
branches, the search tree has at most $4^{2k}=16^k$ leaves. Thus, the algorithm runs in $\mathcal{O}^{\star}(16^k)$ time. The detailed measure analysis for all reduction and branching rules is deferred to Appendix~\ref{app:det-fvs-runtime}.

\section{Exact Weight $s\text{-}t$ Cut}

In this section, we solve the \textsc{Exact Weight $s$-$t$ Cut} problem, where, given a weighted graph $G$, integers $k$ and $W$, and two vertices, $ s$ and $ t$, we are asked whether there exists a vertex $s-t$ cut of size at most $k$ and weight exactly $W$. When the input for {\textsc{Exact Weight $s$-$t$ Cut}} is a directed graph, the problem is called {\textsc{Directed Exact Weight $s$-$t$ Cut}}. In this section, we will prove \Cref{thm:ewstcut}.

Given an instance $I$ = $(G,k,W,s,t)$ of {\textsc{Exact Weight $s$-$t$ Cut}}, a standard reduction gives an equivalent instance $I_d$ = $(G_d,k,W,s,t)$ of {\textsc{Directed Exact Weight $s$-$t$ Cut}}, where $V(G_d) = V(G)$ and for each edge $uv\in E(G)$, two arcs $(u,v)$ and $(v,u)$ are added in $E(G_d)$. In the remaining part of this section, we use $G_d$ as the
directed representation of the original undirected graph $G$.

\textbf{Overview of approach:}
We use a separating family~\cite{DBLP:journals/siamcomp/ChitnisCHPP16} to reduce our problem to a bounded-cardinality Subset Sum test and a cut test. For the latter, we adapt the framework of Banik et al.~\cite{DBLP:conf/esa/BanikFG0J024} for independent vertex $s$-$t$ cuts. We transform vertex cuts into directed arc cuts and apply flow augmentation~\cite{directed_flow_aug} to make a minimal cut of size at most $k$ a minimum cut in an augmented graph. After transforming back to directed vertex cuts, we use the flow paths to construct an auxiliary symmetric digraph and apply the flow-path dynamic programming approach of Feige and Mahdian~\cite{DBLP:conf/stoc/FeigeM06}.

\begin{lemma}[\cite{DBLP:journals/siamcomp/ChitnisCHPP16}]\label{lemma:color-coding}
Given a set $U$ of size $n$ and integers $0\leq a,b \leq n$, one can, in time $2^{\Oh(\min(a,b)\log(a+b))}n\cdot \log n$, construct a family ${\cal F}$ of size at most $2^{\Oh(\min(a,b)\log(a+b))}\cdot\log n$ subsets of $U$, such that the following holds: for any sets $A,B\subseteq U$, with $A\cap B= \emptyset$, $|A|\leq a$, $|B|\leq b$, there exists a set $S\in  {\cal F}$, with $A\subseteq S$ and $B\cap S=\emptyset$.
\end{lemma}

If $s$ and $t$ are already disconnected, then the empty set is an
$s$-$t$ cut, and the problem reduces to finding a set
$S\subseteq V(G)\setminus\{s,t\}$ such that $|S|\leq k$ and $w(S)=W$.
This can be solved by the standard bounded-cardinality Subset Sum
dynamic program. Hence, in the following we assume that $s$ and $t$ are connected.

We replace $k$ by $\min\{k,|V(G)|-2\}$, since only nonterminal
vertices may be selected. We also replace each vertex weight $w(v)$ by $\min\{w(v),W+1\}$. We seek a vertex $s\text{-}t$ cut of cardinality at most $k$ and weight exactly $W$. Let the input $I$ = $(G,k,W,s,t)$ be a \yes instance; then there exists a feasible vertex $s$-$t$ cut $C$ containing an
inclusion-minimal $s$-$t$ cut $C'\subseteq C$. Setting $a=k, b=k$ and $U = V(G)\setminus\{s,t\}$, we invoke Lemma \ref{lemma:color-coding} to obtain, in time $2^{\Oh(k\log k)}n \log n$, a family ${\cal F}$ of size at most $2^{\Oh(k\log k)} \log n$ containing a set $S\in {\cal F}$ with $C'\subseteq S$ and $S\cap (C\setminus C') =\emptyset$. Thus, deciding if $I$ is a \yes instance is equivalent to asking whether there exist $k'\leq k,\ W'\leq W$, and $S\in {\cal F}$ such that there exist
\begin{enumerate}
    \item $C'\subseteq S$ which is a minimal vertex $s\text{-}t$ cut of $G$ of size $k'$ and weight $W'$; and
    \item a subset of $V(G)\setminus (S\cup\{s,t\})$ of size at most $k-k'$ and weight $W-W'$.
\end{enumerate}
For every $k'\leq k, W'\leq W,$ and $S\in {\cal F}$, we apply the cut test described below and check the second condition exactly. The second question is equivalent to a subset sum problem with the target weight being a polynomial of the input size; and thus, for given $k',W',$ and $S$ we can answer it in time polynomial in $n$.

 To prove the theorem, it would suffice if for a given $k'\leq k,\ W'\leq W,$ and $S\in {\cal F}$, we perform the cut test in time $\mathcal{O}^\star{(2^{\Oh(k^4\log k)}})$. To this end, we first reduce the vertex $s\text{-}t$ cut instance to a directed arc $s\text{-}t$ cut instance using a standard reduction to facilitate the application of directed flow augmentation \cite{directed_flow_aug}. The details of the reduction are as follows.
\begin{red}[vertex to arc version]\label{red:vertextoarc}
    Given $G_d$, we create the graph $G'$ as follows.
\begin{itemize}
    \item For every $v\in V(G_d)$, we create two vertices $v_{in}$ and $v_{out}$, and create an arc from $v_{in}$ to $v_{out}$. We set the weight of arc $(v_{in},v_{out})$ in $G'$ to be equal to the weight of $v$ in $G_d$, and call the set of all these arcs $V_{arc}$, and call $S_{arc}$ all those arcs which correspond to the vertex set $S$.
    \item For every arc  $(u,v)\in E(G_d)$, we create $k+1$ arcs $(u_{out},v_{in})$ in $G'$, and set their weights equal to $1$. We call the set containing all these arcs $E_{arc}$.
\end{itemize}
\end{red}

\begin{claim}($\dagger$)\label{claim:reduction1}
     Let $G'$ be obtained using \Cref{red:vertextoarc}. Then $G$ contains a minimal vertex $s\text{-}t$ cut of cardinality $k'$ and weight $W'$ containing only vertices of $S$ if and only if $G'$ contains a minimal arc $s_{out}\text{-}t_{in}$ cut of cardinality $k'$ and weight $W'$ containing only arcs of $S_{arc}$.
\end{claim}

Reduction~\ref{red:vertextoarc} runs in polynomial time and, by Claim~\ref{claim:reduction1}, yields an
equivalent instance asking whether $G'$ contains a minimal
$s_{\mathrm{out}}$-$t_{\mathrm{in}}$ arc cut of cardinality $k'$ and
weight $W'$ that is contained in $S_{\mathrm{arc}}$. The test below accepts whenever such a minimal cut exists.
If it accepts, then $G'$ contains an
$s_{\mathrm{out}}$-$t_{\mathrm{in}}$ arc cut contained in
$S_{\mathrm{arc}}$ of cardinality $k'$ and weight $W'$.

We next apply flow augmentation~\cite{directed_flow_aug} to $G'$.

\smallskip
\noindent
\textbf{Applying Flow Augmentation:} We first recall some terminology from \cite{directed_flow_aug} here.
If $G$ is a graph and $A\subseteq V(G)\times V(G)$, then $G+A$ is the graph $G$ with every ordered pair in $A$ added as an arc with capacity $+\infty$. A set $Z\subseteq E(G)$ is an $s\text{-}t$ cut if it contains no edge of capacity $+\infty$ and there is no path from $s$ to $t$ in $G-Z$. An $s\text{-}t$ cut $Z$
is minimal if no proper subset of $Z$ is an $s\text{-}t$ cut and minimum if it is of minimum possible cardinality.

\begin{theorem}[Theorem 1.2, \cite{directed_flow_aug}] \label{theorem:flow_aug}
    There exists an algorithm that, given a directed graph $G$, two vertices $s,t$ $\in V(G)$, and an integer $k$, in time $\mathcal{O}^\star{(2^{\Oh(k^4\log k)}})$ outputs a family ${\cal{A}}\subseteq 2^{V(G)\times V(G)}$ of cardinality $\mathcal{O}^\star{(2^{\Oh(k^4\log k)}})$ such that for every minimal $s\text{-}t$ cut $Z\subseteq E(G)$ of size at most $k$ there exists $A\in {\cal{A}}$, such that $Z$ remains an $s\text{-}t$ cut in $G+A$ and, furthermore, $Z$ is a minimum $s\text{-}t$ cut in $G+A$.
\end{theorem}

If $G$ is a directed graph and $A\subseteq V(G)\times V(G)$, then $G\oplus A$ is the graph $G$ with every ordered pair in $A$ added as $k+1$ parallel arcs, each with unit weight.

\begin{lemma}[$\dagger$]\label{lemma:directed_flow_aug}
    For a directed graph $G$, vertices $s,t\in V(G)$, a minimal $s\text{-}t$ cut $Z\subseteq E(G)$, and $A\subseteq V(G)\times V(G)$; $Z$ is a minimum $s\text{-}t$ cut of size at most $k$ in $G+A$ if and only if $Z$ is a minimum $s\text{-}t$ cut of size at most $k$ in $G\oplus A$.
\end{lemma}
We invoke Theorem \ref{theorem:flow_aug} with input $G',s_{out},t_{in}$, and $k'$ and obtain a family ${\cal A}$ of size at most $\mathcal{O}^\star{(2^{\Oh(k'^4\log k')}})$ such that for every minimal $s_{out}\text{-}t_{in}$ cut $Z\subseteq E(G')$ of size at most $k'$ there exists $A\in {\cal{A}}$, such that $Z$ remains an $s_{out}\text{-}t_{in}$ cut in $G'+A$ and, furthermore, $Z$ is a minimum $s_{out}\text{-}t_{in}$ cut in $G'+A$.

By Theorem \ref{theorem:flow_aug} and Lemma \ref{lemma:directed_flow_aug}, if $G'$ contains a minimal
$s_{\mathrm{out}}$-$t_{\mathrm{in}}$ cut
$Z\subseteq S_{\mathrm{arc}}$ of size $k'$ and weight $W'$, then
there exists $A\in\mathcal A$ such that $Z$ is a minimum
$s_{\mathrm{out}}$-$t_{\mathrm{in}}$ cut in $G'\oplus A$.
Conversely, if for some $A\in\mathcal A$ there exists a minimum
$s_{\mathrm{out}}$-$t_{\mathrm{in}}$ cut
$Z\subseteq S_{\mathrm{arc}}$ of size $k'$ and weight $W'$ in
$G'\oplus A$, then $Z$ is also an
$s_{\mathrm{out}}$-$t_{\mathrm{in}}$ cut in the original graph
$G'$, since $G'\oplus A$ is obtained from $G'$ only by adding arcs.
Although $Z$ need not be minimal in $G'$, this is sufficient for
soundness of the overall algorithm, since the original Exact Weight
$s$-$t$ Cut problem only requires an $s$-$t$ separator. By the construction of
Reduction~\ref{red:vertextoarc}, $Z$ corresponds to an $s$-$t$ separator
$C'\subseteq S$ in the original graph, and together with the independently
chosen filler set it yields an $s$-$t$ cut of size at most $k$ and weight
exactly $W$. Therefore,
it suffices to test, for every $A\in\mathcal A$, whether
$G'\oplus A$ contains a minimum
$s_{\mathrm{out}}$-$t_{\mathrm{in}}$ cut of size $k'$ and weight
$W'$ containing only arcs from $S_{\mathrm{arc}}$.

To this end, consider a fixed $A\in {\cal A}$; the graph $G'\oplus A$ contains parallel arcs. We arbitrarily index all parallel arcs; for example, if there are $l$ arcs $(u,v)$, we call them $(u,v,1)$ to $(u,v,l)$. For simplicity of notation, we sometimes omit this indexing when referring to the arcs in $S_{arc}$. Recall that by construction, no two parallel arcs belong to $S_{arc}$; thus, it does not introduce ambiguity. We now perform the second reduction, where we reduce the problem of finding a minimum arc $s_{out}\text{-}t_{in}$ cut in $G'\oplus A$ to a problem of finding a minimum vertex cut between two vertices. The reduction is given as follows.
\begin{red}[arc version to vertex version]
\label{red:arctovertex}
    Given $G'\oplus A,s_{out},t_{in}, S_{arc}$, we create the graph $G''$ as follows.
\begin{enumerate}
    \item The arc set of $G'\oplus A$ forms a subset of vertices of $G''$. That is, for every arc $(u,v,i)\in E(G' \oplus A)$, we create a vertex $(u,v,i)$ in $G''$,  and set the weight of the vertex $(u,v,i)$ in $G''$ equal to the weight of arc $(u,v,i)$ in  $E(G'\oplus A)$.
    \item For every pair of connecting arcs in $G'\oplus A$, that is  $(u,v,i),(v,w,j)\in E(G'\oplus A)$, we create an arc $((u,v,i),(v,w,j))$ in  $G''$.

    The first two steps construct the line digraph of $G' \oplus A$.
    \item Create a vertex $s$, and create an arc from $s$ to every vertex $(s_{out},w,i)$ in $ G''$; similarly create a vertex $t$ and create an arc from $(w,t_{in},i)$ to $t$ in $G''$.
    \item  For simplicity of notation, we reuse  $S_{arc}$ to represent vertices of $G''$ corresponding to the arcs $S_{arc}$ of $G'\oplus A$.
\end{enumerate}
\end{red}
\begin{claim}
[$\dagger$]\label{claim:reduction2}
Given $G'\oplus A$, let $G''$ be the graph obtained using
Reduction~\ref{red:arctovertex}. For every $C^*\subseteq E(G'\oplus A)$, $C^*$ is an
$s_{\rm out}$-$t_{\rm in}$ arc cut in $G'\oplus A$ if and only if
the corresponding vertices form an $s$-$t$ vertex cut in $G''$.
This correspondence preserves cardinality and weight.
\end{claim}

Reduction~\ref{red:arctovertex} runs in polynomial time and, by
Claim~\ref{claim:reduction2}, transforms the problem into deciding whether
$G''$ contains a minimum vertex $s$-$t$ cut of size $k'$ and weight
$W'$ that is contained in $S_{\mathrm{arc}}$. We now construct an auxiliary undirected graph $H$.
If the size of a minimum vertex $s$-$t$ cut in $G''$
is not $k'$, we discard the current instance.
Otherwise, let $P_1,\ldots,P_{k'}$ be $k'$ internally
vertex-disjoint directed $s$-$t$ paths in $G''$.
For each $i\in[k']$, let
$Q_i=(v_{i,1},\ldots,v_{i,r_i})$ be the sequence
of vertices of the original undirected graph $G$
corresponding to the vertices of $S_{\mathrm{arc}}$
on $P_i$, in their order of occurrence along $P_i$.
If $r_i=0$ for any $i\in[k']$, we discard the
current instance.

We construct $H$ from the original undirected graph
$G$ by adding edges between consecutive vertices
in the sequence $(s,v_{i,1},\ldots,v_{i,r_i},t)$
for every $i\in[k']$, where $s$ and $t$ are the
original terminals. We retain the weight function
$w$ of $G$ and define
\[
    Z=\bigcup_{i\in[k']}
    \{v_{i,1},\ldots,v_{i,r_i}\}.
\]
\begin{claim}\label{construction3}
The graph $H$ constructed above satisfies the following:
\begin{enumerate}
    \item If $G''$ contains a minimum vertex $s$-$t$ cut
    of size $k'$ and weight $W'$ contained in
    $S_{\mathrm{arc}}$, then $H$ contains a minimum
    vertex $s$-$t$ cut of size $k'$ and weight $W'$
    contained in $Z$.
    \item If $H$ contains a minimum vertex $s$-$t$ cut
    of size $k'$ and weight $W'$ contained in $Z$,
    then $G$ contains a vertex $s$-$t$ cut of size
    $k'$ and weight $W'$ contained in $S$.
\end{enumerate}
\end{claim}

\begin{proof}
Since the paths $P_1,\ldots,P_{k'}$ are internally
vertex-disjoint, the sequences $Q_1,\ldots,Q_{k'}$
are pairwise vertex-disjoint. Hence, by construction,
$H$ contains $k'$ internally vertex-disjoint $s$-$t$
paths, and every vertex $s$-$t$ cut in $H$ has size
at least $k'$.

To prove the first statement, let $C^*\subseteq
S_{\mathrm{arc}}$ be a minimum vertex $s$-$t$ cut
in $G''$ of size $k'$ and weight $W'$, and let
$C_H$ be the corresponding set of vertices of $G$.
Since $C^*$ contains exactly one vertex from each
$P_i$, the set $C_H$ contains exactly one vertex
from each $Q_i$. Let $L$ consist of $s$ and all
vertices preceding the vertex of $C_H$ in each
$Q_i$, and let $R$ consist of $t$ and all vertices
succeeding it.

By Claim~\ref{claim:reduction2}, $C^*$ also corresponds to an arc cut
in $G'\oplus A$. By the construction of $L$ and $R$,
for every $u\in L$, $u_{\mathrm{out}}$ is reachable
from $s_{\mathrm{out}}$ in $(G'\oplus A)-C^*$,
and for every $v\in R$, $t_{\mathrm{in}}$ is
reachable from $v_{\mathrm{in}}$ in
$(G'\oplus A)-C^*$.

Suppose that there exists a path in $G-C_H$ between
some $u\in L$ and $v\in R$. By Reduction~\ref{red:vertextoarc}, this
gives a directed path from $u_{\mathrm{out}}$ to
$v_{\mathrm{in}}$ in $(G'\oplus A)-C^*$.
Consequently, $t_{\mathrm{in}}$ is reachable from
$s_{\mathrm{out}}$ in $(G'\oplus A)-C^*$,
a contradiction.

Thus, no connected component of $G-C_H$ contains
vertices from both $L$ and $R$. Since every added
edge in $H-C_H$ has both endpoints in $L$ or both
endpoints in $R$, $C_H$ is an $s$-$t$ cut in $H$.
Moreover, $C_H\subseteq Z$, $|C_H|=k'$ and
$w(C_H)=W'$. Hence, $C_H$ is a minimum $s$-$t$
cut in $H$ of weight exactly $W'$.

The second statement follows from the fact that
$G$ is a spanning subgraph of $H$ and $Z\subseteq S$.
\end{proof}
\begin{tcolorbox}
[enhanced,title={\color{black} {\textsc{Directed Constrained Min Exact Weight $s\text{-}t$ Cut}} ($s$-$t$ minEWC)}, colback=white, boxrule=0.5pt,
	attach boxed title to top left={xshift=2.2mm, yshift*=-2.5mm},
	boxed title style={size=small,frame hidden,colback=white}]
\textbf{Input:} An instance $I$ = $(G,k,W,s,t,Z)$, where $G=(V,E)$ is a directed, vertex-weighted graph with weight function $w: V\to [l]$, where $l\le |V|^{\Oh(1)}$, $k\in \mathbb{N}$, $s,t\in V(G)$, and $Z\subseteq V(G)$.\newline
\textbf{Output:} \yes, if $G$ contains a minimum $s$-$t$ cut of size $k$ and weight exactly $W$ containing only vertices from $Z$; \no otherwise.
\end{tcolorbox}
A directed graph is called symmetric if, for every
arc $(u,v)$, it also contains the arc $(v,u)$.
\begin{lemma}[$\dagger$]
\label{lemma:dirminstcut}
If the input graph is symmetric, then $s$-$t$ minEWC
can be solved in time $2^{\Oh(k)}(W+1)n^{\Oh(1)}$.
\end{lemma}

\paragraph{Proof idea.}
We first check that the minimum $s$-$t$ cut size is $k$; otherwise, we return No. By Menger's theorem, fix $k$ internally vertex-disjoint $s$-$t$ paths $P_1,\ldots,P_k$. A nonterminal vertex is critical~\cite{DBLP:conf/esa/BanikFG0J024} if every collection of $k$ internally vertex-disjoint $s$-$t$ paths contains it, or equivalently, if it belongs to some minimum $s$-$t$ cut. Every minimum cut contains exactly one critical vertex from each $P_i$.

Following Banik et al.~\cite{DBLP:conf/esa/BanikFG0J024}, we order the critical vertices along these paths and construct a sequence of prefix subgraphs. The boundary of each prefix consists of its last two critical layers, containing at most two critical vertices per path. The dynamic program colors these boundary vertices silver, tan, or black. Black vertices represent selected cut vertices and must belong to $Z$; on each path, silver vertices precede the selected black vertex and tan vertices follow it. A valid coloring forbids non-critical connections between silver and tan critical vertices. The colors of critical vertices impose color requirements on non-critical vertices. If a non-critical vertex is forced to be both silver and tan, the coloring is rejected. Thus, the colors of non-critical vertices need not be stored in the DP state.

A state records the coloring of at most $2k$ boundary vertices and the total weight of black vertices selected so far. Successive states must agree on their common boundary, and the weight increases by the weight of the newly introduced critical vertex exactly when it is colored black. We accept if the final coloring extends to a valid coloring of the whole graph with $s$ silver, $t$ tan, and total black weight exactly $W$. Since the input graph is symmetric, so is non-critical connectivity. Thus, the decomposition property guarantees that a critical vertex leaving the boundary has no non-critical connection to any future critical vertex in either direction, allowing validity to be checked locally during each transition. There are at most $3^{2k}(W+1)$ states per prefix, polynomially many prefixes, and a constant number of color choices per transition. Since $W$ is polynomially bounded, the running time is $\Oh^\star(2^{\Oh(k)})$.

Let $H_d$ be the symmetric digraph obtained from $H$
by replacing every edge $uv$ with two arcs $(u,v)$
and $(v,u)$, retaining the vertex weights.
Since $H$ and $H_d$ have identical vertex $s$-$t$
cuts, by Claim~\ref{construction3}, it suffices to apply
Lemma~\ref{lemma:dirminstcut} to the instance
$(H_d,k',W',s,t,Z)$.
Each such instance can be solved in time
$2^{\Oh(k)}(W+1)n^{\Oh(1)}$.
Since we enumerate at most $W+1$ choices of $W'$,
the overall dependence on $W+1$ is quadratic.
Together with the separating-family construction,
flow augmentation, the two reductions above, and
the polynomial-time construction of $H$ and $H_d$,
this gives a total running time of
$2^{\Oh(k^4\log k)}(W+1)^2N^{\Oh(1)}$.
This completes the proof of \Cref{thm:ewstcut}.

\bibliographystyle{splncs04}
\bibliography{ref}

\newpage
\appendix
\renewcommand*{\theHsection}{appendix.\Alph{section}}
\section{Why we assume polynomially bounded $W$}\label{app:whypolyW}
\textsc{$k$-Subset Sum:} Given integers $a_1,\cdots,a_n$, a target $W$, and an integer $k$, decide whether
there exists a subset $S\subseteq [n]$ with $|S|=k$ such that $\sum_{i\in S} a_i = W$.
This problem is known to be $\mathrm{W}[1]$-hard parameterized by $k$~\cite{DBLP:conf/esa/AbboudLW14}.

We first observe that the ``exactly $k$'' and ``at most $k$'' variants
are equivalent under a padding argument. Let
\[
    M=1+|W|+\sum_{i=1}^{n}|a_i|,
    \qquad
    a'_i=a_i+M,
    \qquad\text{and}\qquad
    W'=W+kM.
\]
In particular, all the padded weights $a'_i$ are positive.\\
Suppose that $T\subseteq[n]$, with $|T|=r\leq k$, satisfies
\[
    \sum_{i\in T}a'_i=W'.
\]
Then
\[
    \sum_{i\in T}a_i-W=(k-r)M.
\]
On the other hand,
\[
    \left|\sum_{i\in T}a_i-W\right|
       \leq \sum_{i=1}^{n}|a_i|+|W|<M.
\]
Therefore $r<k$ is impossible. Hence $r=k$, and consequently
\[
    \sum_{i\in T}a_i=W.
\]
The converse direction is immediate: every solution of size exactly
$k$ and weight $W$ has padded weight $W+kM=W'$.

Now we give the reduction. Consider the padded instance
$(a'_1,\ldots,a'_n,W',k)$ defined above, where
$a'_i=a_i+M$ for every $i\in[n]$ and $W'=W+kM$.
We construct an edgeless graph on vertices $v_1,\ldots,v_n$, where
$v_i$ has weight $a'_i$, and ask whether there exists a vertex set
$X$ of size at most $k$ whose total weight is exactly $W'$.
Since the graph is edgeless, every vertex set is a vertex cover.
By the padding argument above, such a set $X$ exists if and only if
the original $k$-\textsc{Subset Sum} instance has a solution.
Consequently, without restricting $W$, \textsc{Exact Weight Vertex Cover}
is W[1]-hard even on edgeless graphs. For this reason, we focus on the
natural regime in which the target weight $W$ is polynomially bounded in
the input size.

This construction establishes $\mathrm{W[1]}$-hardness for all the
exact-weight problems considered in the paper. An edgeless graph is a
forest and is bipartite, so every vertex subset is a vertex cover, a
feedback vertex set, and an odd cycle transversal.

For every $d\geq 2$, \textsc{Exact Weight Vertex Cover} is a special
case of \textsc{Exact Weight $d$-Hitting Set}: replace every graph edge
by the corresponding two-element set. Equivalently, the above edgeless
construction can be viewed as a hitting-set instance with an empty
family of constraints; this observation also applies when $d=1$.

For \textsc{Exact Weight $s$--$t$ Cut}, introduce two already
disconnected terminals $s$ and $t$, together with one isolated vertex
$v_i$ of weight $a'_i$ for every input number. Every subset of
$\{v_1,\ldots,v_n\}$ is then an $s$--$t$ cut. Thus, a cut of size at
most $k$ and weight exactly $W'$ exists if and only if the original
\textsc{$k$-Subset Sum} instance is a \yes-instance.

\section{Preliminaries}
\label{app:preliminaries}
In this section, we introduce the basic definitions and notation used throughout the paper.

For a subset $S\subseteq V(G)$, the graph obtained by deleting $S$ from $G$ is denoted by $G-S$. Similarly, for an edge set $F\subseteq E(G)$, the graph obtained by deleting $F$ from $G$ is denoted by $G-F$. When a single vertex $v$ or a single edge $e$ is removed, we write $G-v$ or $G-e$, respectively.
For a weighted graph $G=(V,E)$ with weight function $w:V(G)\rightarrow \mathbb{N}$, the weight of a vertex set $S\subseteq V(G)$ is defined as $w(S)=\sum_{v\in S} w(v)$. Whenever the graph is restricted to a vertex subset, we reuse $w$ to denote
the restriction of the weight function to the current vertex set.

Throughout, the input graph is simple, but intermediate graphs obtained by
suppressing degree-two vertices may be multigraphs containing parallel edges
and loops. We retain all edge copies, regard a loop as a cycle of length one
and two parallel edges as a cycle of length two, and count degrees with
multiplicity, where a loop contributes two to the degree of its incident vertex.
When sampling an edge uniformly at random, all edge copies are treated as
distinct edges. If the sampled edge is a loop, its incident vertex is selected.

A set $S\subseteq V(G)$ is called a \emph{feedback vertex set} of $G$ if $G-S$ contains no cycles, that is, the graph $G-S$ is a forest. A set $S\subseteq V(G)$ is called an \emph{odd cycle transversal} of $G$ if $G-S$ contains no odd cycle. Equivalently, $G-S$ is a bipartite graph. Given a universe $U$ and a family $\mathcal{F}\subseteq 2^{U}$ such that $|F|\le d$ for all $F\in\mathcal{F}$, a set $H\subseteq U$ is called a \emph{$d$-hitting set} of $(U,\mathcal{F})$ if $H\cap F\neq\emptyset$ for every $F\in\mathcal{F}$.
\section{Proof of \Cref{thm:ewvc}}
We will use the following theorem as a subroutine in our branching algorithm for solving \ewvc.
\begin{lemma}\label{th:treewidthvc}
Let $(G, w, k, W)$ be an instance of EWVC, and a nice tree decomposition of $G$ of width $\tau$ is given, then there exists an algorithm solving EWVC in time $2^\tau (W+1)^2 n^{\Oh(1)}$.
\end{lemma}
\begin{proof}
Let $\mathcal{T}=(T,\beta:V(T)\rightarrow 2^{V(G)})$ be a nice tree decomposition of the input graph $G$ of width $\tau$. For a node $t\in V(T)$, we define the dynamic programming state $M_t[X,k',W']=\textbf{1}$ if and only if there exists a vertex cover $S$ of $G_t$ such that $|S|\le k'$, $w(S)=W'$, and
$S\cap \beta(t)=X$. The input instance is a \yes instance if and only if $M_r[\emptyset,k,W]=\textbf{1}$, where $r$ is the root of the tree decomposition $\cal T$ of $G$. We describe the dynamic programming recursion and simultaneously prove the correctness of the algorithm by a bottom-up induction along the tree decomposition. To this end, we will maintain the invariant:
\begin{tcolorbox}
    $M_t[X,k',W']=\textbf{1}$ if and only if there exists a vertex cover \(S\) of \(G_t\) with \(|S|\le k'\), \(w(S)=W'\), and \(S \cap \beta(t)=X\).
\end{tcolorbox}

For every $t\in V(T)$, if $X\subseteq\beta(t)$ is not a vertex cover of $G[\beta(t)]$, set $M_t[X,k',W']=\textbf{0}$ for all $k'$ and $W'$.\\
\smallskip
\textbf{Leaf Node (Base Case):} Let $t$ be a leaf node, i.e., $\beta(t)=\emptyset$. Since $G_t$ does not have any vertex or edge, we can only choose nothing for a vertex cover. So, we set $M_t[\emptyset,k',W']=\textbf{1}$ for all $0\le k'\le k$ if and only if $W'=0$.\\
\smallskip
\textbf{Introduce Node:} Let $t'$ be the child of the introduce node $t$ with $\beta(t)=\beta(t')\cup \{v\}$. Then
\[
M_t[X,k',W']=
\begin{cases}
M_{t'}[X\setminus\{v\},\,k'-1,\,W'-w(v)], & \text{if } v\in X,\\[4pt]
M_{t'}[X,\,k',\,W'], & \text{if } v\notin X \text{ and } N(v)\cap\beta(t)\subseteq X.
\end{cases}
\]
Now we show that $M_t[X,k',W']$ is set to \textbf{1} if and only if there exists a vertex cover $S$ of $G_t$ such that $|S|\le k'$, $w(S)=W'$, and $S\cap \beta(t)=X$.

First, let us suppose that $M_t[X,k',W']=\textbf{1}$. This means $X$ is a vertex cover of $\beta(t)$ and $M_{t'}[X\setminus\{v\},\,k'-1,\,W'-w(v)]=\textbf{1}$ or $M_{t'}[X\setminus\{v\},\,k',\,W']=\textbf{1}$ depending on the cases whether $v\in X$ or not.
\begin{itemize}
    \item Let $v\in X$, then by the above recurrence, $M_{t'}[X\setminus\{v\},\,k'-1,\,W'-w(v)]=\textbf{1}$. By the induction hypothesis, there exists a vertex cover $S'$ of $G_{t'}$ such that $|S'|\le k'-1$, $w(S')=W'-w(v)$, and $S'\cap \beta(t')=X\setminus\{v\}$. Since $G_{t'}=G_t-v$, $S'\cup\{v\}$ is a vertex cover of $G_t$ such that $|S'\cup \{v\}|\le k'$, $w(S'\cup\{v\})=W'$, and $(S'\cup\{v\})\cap\beta(t)=X$. Hence, the latter part of the invariant holds.

    \item Let $v\notin X$, then by the recurrence, $N(v)\cap\beta(t)\subseteq X$ and $M_{t'}[X,\,k',\,W']=\textbf{1}$. By the induction hypothesis, there exists a vertex cover $S'$ of $G_{t'}$ such that $|S'|\le k'$, $w(S')=W'$, and $S'\cap \beta(t')=X$. Since $N(v)\cap\beta(t)\subseteq X\subseteq S'$, $S'$ itself is a vertex cover of $G_t$ such that $|S'|\le k'$, $w(S')=W'$, and $S'\cap \beta(t)=X$, which is the latter part of the invariant.
\end{itemize}

Conversely, let us assume that the latter part of the invariant holds, i.e., there exists a vertex cover $S$ of $G_t$ such that $|S|\le k'$, $w(S)=W'$, and $S\cap \beta(t)=X$, and we need to show that $M_t[X,k',W']$ will be set to \textbf{1}.

\begin{itemize}

    \item If $v\in X$, then $S\setminus\{v\}$ is a vertex cover of $G_{t'}$ such that $|S\setminus\{v\}|\le k'-1$, $w(S\setminus\{v\})=W'-w(v)$, and $(S\setminus\{v\})\cap \beta(t')=X\setminus\{v\}$. Therefore, by the induction hypothesis, $M_{t'}[X\setminus\{v\},k'-1,W'-w(v)]=\textbf{1}$ and hence $M_t[X,k',W']=\textbf{1}$ by the recurrence.

    \item If $v\notin X$. Since $S$ is a vertex cover of $G_{t}$, $N(v)\cap G_t\subseteq S$, and therefore $N(v)\cap \beta(t)\subseteq X$ (because all neighbors of $v$ in $G_t$ are present in $\beta(t)$). Also, $S$ is a vertex cover of $G_{t}$, so $S$ is also a vertex cover of $G_{t'}$ because $G_{t'}$ is a subgraph of $G_{t}$ obtained by removing $v$ and $v\notin S$. Therefore, in this case, $N(v)\cap\beta(t)\subseteq X$, and by the induction hypothesis $M_{t'}[X,k',W']=\textbf{1}$. So, by the recurrence, $M_{t}[X,k',W']$ is set to \textbf{1}.

\end{itemize}
\smallskip
\textbf{Forget Node:} Let $t'$ be the child of the forget node $t$ with $\beta(t)=\beta(t')\setminus \{v\}$. Then
\[
M_t[X,k',W']=M_{t'}[X\cup\{v\},k',W']\vee M_{t'}[X,k',W'].
\]
As before, assume that the former part of the invariant holds, i.e., $M_t[X,k',W']$ is set to \textbf{1}. We will show that the latter part of the invariant holds. Since $M_t[X,k',W']$ is set to be \textbf{1}, either of $M_{t'}[X\cup\{v\},k',W']$ or $M_{t'}[X,k',W']$ must be \textbf{1}.

\begin{itemize}

    \item If $M_{t'}[X\cup\{v\},k',W']=\textbf{1}$, then by the induction hypothesis, there exists a vertex cover $S'$ of $G_{t'}$ such that $|S'|\le k'$, $w(S')=W'$, and $S'\cap \beta(t')=X\cup \{v\}$. Since $G_t=G_{t'}$, $S'$ is also a vertex cover of $G_t$ and $S'\cap\beta(t)=X$. Hence, the latter part of the invariant holds.

    \item If $M_{t'}[X,k',W']=\textbf{1}$, then by the induction hypothesis, there exists a vertex cover $S'$ of $G_{t'}$ such that $|S'|\le k'$, $w(S')=W'$, and $S'\cap \beta(t')=X$. By the same argument as above, the latter part of the invariant holds.

\end{itemize}

Conversely, let us assume the latter part of the invariant holds, i.e., there exists a vertex cover $S$ of $G_t$ such that $|S|\le k'$, $w(S)=W'$, and $S\cap \beta(t)=X$ and we need to show that $M_t[X,k',W']$ will be set to \textbf{1}. Since $G_t=G_{t'}$, $S$ is also a vertex cover of $G_{t'}$ and $S\cap\beta(t')=X\cup\{v\}\text{ or } X$ depending on the fact where $S$ contains $v$ or not. Hence, by the induction hypothesis, either $M_{t'}[X\cup\{v\},k',W']$ or $M_{t'}[X,k',W']$ is \textbf{1}. Therefore, the recurrence sets $M_t[X,k',W']$ to \textbf{1}.\\
\smallskip
\textbf{Join Node:} Let $t_1$ and $t_2$ be the children of the join node $t$ with $\beta(t)=\beta(t_1)=\beta(t_2)$. Then
\[
M_t[X,k',W']=
\bigvee\limits_{0\le i\le k',\, 0\le j\le W'} \big\{M_{t_1}[X,i+|X|,j+w(X)]~\wedge ~M_{t_2}[X,k'-i,W'-j] \ \big\}.
\]
As in the previous cases, we first suppose that the former part of the invariant holds, i.e., $M_t[X,k',W']=\textbf{1}$. We will show that the latter part of the invariant holds. Since $M_t[X,k',W']=\textbf{1}$, there exists some $0\le i\le k'$ and $0\le j\le W'$ such that $M_{t_1}[X,i+|X|,j+w(X)]$ and $M_{t_2}[X,k'-i,W'-j]$ are \textbf{1}. By the induction hypothesis, there exist vertex covers $S_1$ of $G_{t_1}$ and $S_2$ of $G_{t_2}$ such that $|S_1|\le i+|X|$, $w(S_1)=j+w(X)$, $S_1\cap \beta(t_1)=X$, $|S_2|\le k'-i$, $w(S_2)=W'-j$, and $S_2\cap \beta(t_2)=X$. Then $S=S_1\cup S_2$ is a vertex cover of $G_t$ because $E(G_t)=E(G_{t_1})\cup E(G_{t_2})$. Since $S_i \cap \beta(t_i) = X$ and $\beta(t_i) = \beta(t)$ for $i\in[2]$, if there exists a vertex $v \in S_1 \cap S_2$ with $v \notin X$, then the third property of the tree decomposition is violated for the vertex $v$. Hence, $S_1\cap S_2=X$, so $|S|=|S_1|+|S_2|-|X|\le (i+|X|)+(k'-i)-|X|=k'$, and $w(S)=w(S_1)+w(S_2)-w(X)=(j+w(X))+(W'-j)-w(X)=W'$. Since $S_i\cap\beta(t_i)=X$ for all $i\in[2]$ and $\beta(t)=\beta(t_{1})=\beta(t_2)$, $S\cap \beta(t)=X$. Hence, there exists a vertex cover $S$ of $G_t$ such that $|S|\le k'$, $w(S)=W'$, and $S\cap\beta(t)=X$, which establishes the latter part of the invariant.

Conversely, let us assume the latter part of the invariant holds, i.e., there exists a vertex cover $S$ of $G_t$ such that $|S|\le k'$, $w(S)=W'$, and $S\cap \beta(t)=X$ and we need to show that $M_t[X,k',W']$ will be set to \textbf{1}. Consider the sets $S_i=S\cap V(G_{t_i})$ for $i\in[2]$. Since $G_{t_i}$ is a subgraph of $G_t$, $S_i$ is a vertex cover of $G_{t_i}$ for all $i\in[2]$. Also, $\beta(t)=\beta(t_1)=\beta(t_2)$ and $S\cap\beta(t)=X$, so by definition of $S_i$, $S_i\cap\beta(t_i)=X$. Note that $S_1\cap S_2=X$. Since $S_1$ contains $X$, let $|S_1|=i+|X|$ for some $0\le i\le k'$ (because $|S|\le k'$). Now, $k'\ge|S|=|S_1|+| S_2|-|S_1\cap S_2|=(i+|X|)+|S_2|-|X|=i+|S_2|$, which means $|S_2|\le k'-i$. Similarly, let $w(S_1)=j+w(X)$ for some $0\le j\le W'$ (because $w(S)=W'$). Now, $W'= w(S)=w(S_1)+w(S_2)-w(S_1\cap S_2)=(j+w(X))+w(S_2)-w(X)=j+w(S_2)$, which means $w(S_2)= W'-j$. Therefore, by the induction hypothesis, for some $0\le i\le k'$ and $0\le j\le W' ,~ M_{t_1}[X,i+|X|,j+w(X)]~\wedge ~M_{t_2}[X,k'-i,W'-j]=\textbf{1}$. Hence, the recurrence sets $M_t[X,k',W']$ to \textbf{1}, establishing the former part of the invariant.

\noindent\textbf{Running Time:}
The number of entries in the table for each node is
$\Oh(2^\tau(k+1)(W+1))$. Each entry at a leaf, introduce,
or forget node requires a constant number of table lookups,
whereas each entry at a join node requires considering
$\Oh((k+1)(W+1))$ choices of $i$ and $j$.
Since we may assume that $k\leq n$, the total running time
is $2^\tau(W+1)^2n^{\Oh(1)}$.
\end{proof}

The dynamic program returns a corresponding vertex cover by
backtracking through the entries used to obtain a true root
entry; if the root entry is false, it returns $\bot$.

Let $\twvc(G,w,k,W)$ be the algorithm that constructs a nice tree decomposition of $G$ with $\Delta(G)\le 2$, then calls the algorithm in \Cref{th:treewidthvc}, and returns a corresponding vertex cover by backtracking
through the DP table, or $\bot$ if none exists. Thus, the overall time taken for $\twvc$ with input $(G, w, k, W)$ is the time taken to compute nice-tree decomposition, which is $n^{\mathcal{O}(1)}$ for graphs with maximum degree at most 2 and the time to run the algorithm in \Cref{th:treewidthvc}, which is $2^\tau(W+1)^2n^{\Oh(1)}$. We now mention the branching rule.
\begin{branchvc}\label{branch:vc}
Let $(G,w,k,W)$ be an instance of \ewvc and let $v \in V(G)$ be a vertex with $\deg_G(v) \ge 3$. Then we branch into the following two cases:
\begin{enumerate}
    \item $I_1=(G-v,w,k-1,W-w(v))$.
    \item $I_2=(G-N[v],w,k-|N(v)|,W-w(N(v)))$.
\end{enumerate}
\end{branchvc}
\begin{lemma}\label{lem:branchiff}
\Cref{branch:vc} is safe.
\end{lemma}

\begin{proof}

 For the forward direction, let $S$ be a vertex cover of $G$ such that $|S|\le k$ and $w(S)=W$. Let $v \in V(G)$ be the vertex with $\deg_G(v) \ge 3$, on which \Cref{branch:vc} has been applied. Now we have two cases.

\begin{description}
    \item[Case 1:] If $v\in S$, then let $S' = S\setminus\{v\}$. Then, $S'$ is a vertex cover of $G-v$ because $(G-v)-S'=G-S$. Moreover, $|S'| = |S|-1 \le k-1$ and $w(S') = W - w(v)$. Thus $(G-v, w, k-1, W-w(v))$ is a \yes-instance of EWVC.

    \item[Case 2:] If $v\notin S$, then all neighbors of $v$ must belong to $S$ since $S$
    is a vertex cover. Hence $N(v)\subseteq S$. Then $S\setminus N(v)$ is a vertex cover of $G-N[v]$, because $(G-N[v])-(S\setminus N(v))$ is a subgraph of $G-S$. Furthermore, $
    |S\setminus N(v)| = |S| - |N(v)| \le k - |N(v)| \text{ and }w(S\setminus N(v)) = W - w(N(v))$. Thus $(G-N[v], w, k-|N(v)|, W-w(N(v)))$ is a \yes-instance.
\end{description}

In the backward direction, suppose that at least one of $I_1$ or $I_2$ is a \yes-instance. We show that in either case, $(G,w,k,W)$ is a \yes-instance.

\begin{description}
    \item[Case 1:] If $I_1$ is a \yes-instance, let $S$ be a vertex cover of $G-v$ with $|S|\le k-1$ and $w(S)=W-w(v)$. Then $S\cup\{v\}$ is a vertex cover of $G$, since $(G-v)-S=G-(S\cup\{v\})$. Moreover, $|S\cup\{v\}|\le k$ and $w(S\cup\{v\})=W$. Hence $(G,w,k,W)$ is a \yes-instance.

    \item[Case 2:] If $I_2$ is a \yes-instance, let $S$ be
    a vertex cover of $G-N[v]$ with $|S|\le k-|N(v)|$ and
    $w(S) = W-w(N(v))$. Then $S\cup N(v)$ is a vertex cover of $G$, because all edge incident to $v$ is covered by
    some vertex of $N(v)$, all edge with an endpoint in $N(v)$ is covered by $N(v)$, and all remaining edges lie in $G-N[v]$ and are covered by $S$. Furthermore, $|S\cup N(v)|\le k$ and $w(S\cup N(v))=W$. Hence $(G,w,k,W)$ is a \yes-instance.
\end{description}
\end{proof}
\begin{algorithm}[ht!]
    \caption{\tt FPT-EWVC}
    \label{alg:ewvc}
    \KwInput{An instance $(G,w,k,W)$ of EWVC}
    \KwOutput {A vertex cover $S$ of $G$ such that $|S|\leq k$
and $w(S)=W$, if one exists; $\bot$, otherwise.}
    Initialize \texttt{FPT-EWVC}$(G,w,k,W)\gets \emptyset$\\
    \uIf{$k<0$ or $W<0$}{
        \Return $\bot$\tcp*{\scriptsize No valid solution}\label{line:basecase}
    }
    \uElseIf{there exists $v\in V(G)$ with $\deg_G(v)\ge 3$}{
    Let $S_1 \gets \texttt{FPT-EWVC}(G-v,w',k-1,W-w(v))$ and \\
    $S_2 \gets \texttt{FPT-EWVC}(G-N[v],w'',k-|N(v)|,W-w(N(v)))$\\
    \uIf{$S_1$ and $S_2$ both are $\bot$}{return $\bot$}
    \uElseIf{$S_1 \neq \bot$}{\Return $S_1\cup\{v\}$}
    \Else(\tcp*[f]{\scriptsize $S_2 \neq \bot$}){\label{line:branch}\Return $S_2\cup N(v)$}}
    \Else(\tcp*[f]{\scriptsize $\Delta(G) \le 2$}){\Return $\twvc(G,w,k,W)$\label{line:twvc}
    }
\end{algorithm}
\begin{lemma}\label{lem:correctness}
    $(G,w,k, W)$ is a \yes instance if and only if Algorithm~\ref{alg:ewvc} returns a vertex cover $S \subseteq V(G)$ of size at most $k$ that satisfies $w(S) = W$.
\end{lemma}

\begin{proof}
 The reverse direction is obvious since the vertex cover $S$ of size at most $k$ that satisfies $w(S) = W$, is a witness that $(G,w,k, W)$ is a \yes instance. Now we prove the forward direction. In particular, we want to show that if $(G,w,k,W)$ is a \yes-instance, then Algorithm~\ref{alg:ewvc} correctly returns a vertex cover of size at most $k$ and weight exactly $W$.

    We prove the correctness by induction on $k$.

    \textbf{Base Case:} When $k < 0$ or $W < 0$, then clearly no solution of size less than $0$ exists and the algorithm correctly returns $\bot$ in \autoref{line:basecase} of Algorithm~\ref{alg:ewvc}.

    \textbf{Induction hypothesis:} For all graph $G$ and all parameter $k'< k$, it holds that if $(G,w,k',W)$ is a \yes-instance, then Algorithm~\ref{alg:ewvc} correctly returns a vertex cover of size at most $k'$ and weight exactly $W$.

    \textbf{Inductive Step:} Let $S$ be a vertex cover of size at most $k$ and $w(S) = W$ in $G$. If $\Delta(G) \le 2$, then we know that $G$ is a collection of isolated vertices, paths, and cycles. It implies that the treewidth of $G$ is upper bounded by $2$. Then \Cref{th:treewidthvc} computes a vertex cover of size at most $k$ with $w(S) = W$ in \autoref{line:twvc} of Algorithm~\ref{alg:ewvc}. The correctness of that follows from the correctness of \Cref{th:treewidthvc}. Otherwise, we know that there is a vertex $v \in V(G)$ with $\deg_G(v) \ge 3$. Since the precondition of \Cref{lem:branchiff} satisfies, it follows that at least one of $(G-v, w, k-1, W - w(v))$ and $(G - N[v], w, k-|N(v)|, W - w(N(v)))$ is a \yes-instance. Without loss of generality, we assume that $(G-v, w, k-1, W - w(v))$ is a \yes instance; the argument for the other is similar. Since $k-1 < k$, by induction hypothesis, Algorithm~\ref{alg:ewvc} correctly returns a vertex cover $S'$ of size at most $k-1$ and $w(S') = W - w(v)$. Now let $\widehat{S} := S' \cup \{v\}$. Clearly $|\widehat{S}| \le k$ and it is a vertex cover of $G$. Further we have that, $w(\widehat{S})=W$.
 \end{proof}
This leads to the proof of \Cref{thm:ewvc}.

\begin{proof}[Proof of \Cref{thm:ewvc}]
The existence of an algorithm for EWVC and its correctness directly follows from \Cref{lem:correctness}.\\
\textbf{Running time:} To compute the running time of the algorithm, we look at the bounded search tree formed by the branching algorithm. The branching vector is $(1,3)$, whose branching number is the positive
root $\rho$ of $\rho^3=\rho^2+1$. Since $\rho<1.46558$, the number of
nodes is $\Oh^\star(1.46558^k)$. Now, at all nodes of the search tree apart from the leaf nodes, we take polynomial time by finding whether there exists a vertex of degree at least 3. At the leaves of the search tree, we have graphs with
maximum degree at most $2$ and hence treewidth at most $2$.
By Lemma~\ref{th:treewidthvc}, each leaf instance can
be solved in time $(W+1)^2n^{\Oh(1)}$. Thus, the overall
running time is $1.46558^k(W+1)^2n^{\Oh(1)}$, which is
$\Oh^\star(1.46558^k)$ since $W\leq n^{\Oh(1)}$.

\end{proof}

\section{Proof of \Cref{thm:ewdhs}}

We now state an algorithm for \textsc{$d$-Hitting Set}, which is derived from the best-known algorithm for \vc \cite{DBLP:conf/stacs/0001N24}.
\begin{theorem}[\cite{DBLP:books/sp/CyganFKLMPPS15,DBLP:conf/stacs/0001N24}]
\label{th:dHS}
    There exists an algorithm solving \textsc{$d$-Hitting Set} in time $\mathcal{O}^\star((d-1+0.25284)^k)$.
\end{theorem}
\begin{lemma}\label{lem:d-1 to d}
For all $d \geq 3$, if there exists an algorithm solving \textsc{Exact Weight $(d-1)$-Hitting Set} in time $\mathcal{O}^\star((d-2+0.46558)^k)$, then there exists an algorithm solving \ewdhs in time $\mathcal{O}^\star((d-1+0.46558)^k)$.
\end{lemma}
\begin{proof}
Let $\cal A$ be an algorithm running in time $\mathcal{O}^\star((d-2+0.46558)^k)$ solving \textsc{Exact Weight $(d-1)$-Hitting Set}. We will give an algorithm $\mathcal{A}'$ for \ewdhs using $\mathcal{A}$ as follows. Let $I=(U,w,\F,k,W)$ be an instance of \ewdhs. We can find a hitting set of $\F$ of size at most $k$ in time $\mathcal{O}^\star((d-1+0.25284)^k)$ using the algorithm of \Cref{th:dHS}. If it returns \no, then there is no hitting set of $\F$ size at most $k$, and hence there is no hitting set of size at most $k$ and weight exactly $W$. Otherwise, we get a hitting set $Z\subseteq U$ of $\F$ of size at most $k$. Now, for all $X\subseteq Z$ with $w(X)\le W$, we construct an instance $I_X=(U\setminus Z,w',\F',k-|X|,W-w(X))$ of \textsc{Exact Weight $(d-1)$-Hitting Set}, where $\F'=\{F\setminus Z\mid F\in\F \text{ and } F\cap X=\emptyset \}$. Since $Z$ is a hitting set of $\F$, $|F\setminus Z|\le d-1$ for all $F\in\F$. It follows that $I_X$ is an instance of \textsc{Exact Weight $(d-1)$-Hitting Set} for all $X \subseteq Z$. We branch into $2^{|Z|}$ instances $\{I_X\}_{X \subseteq Z}$ and return \yes for $\mathcal{A}'(U,w,\F,k,W)$ if there exists some $ X \subseteq Z$ such that $\mathcal{A}(I_X)$ returns \yes, and \no otherwise. The correctness of $\cal A'$ follows through the following claim.
   \begin{claim}
$I$ is a \yes instance of \ewdhs if and only if there exists a set $X\subseteq Z$ such that $I_X$, as defined above, is a \yes instance of \textsc{Exact Weight $(d-1)$-Hitting Set}.
   \end{claim}
   \begin{proof}
       For the forward direction, let $I=(U,w,\F,k,W)$ be a \yes instance of \ewdhs, i.e., there exists a hitting set $S\subseteq U$ of $\F$ such that $|S|\le k$ and $w(S)=W$. Let $S\cap Z=X$, we claim that $I_X$ is a \yes instance of \textsc{Exact Weight $(d-1)$-Hitting Set} and $S\setminus X\subseteq U\setminus Z$ is the respective solution. Since $S$ is a hitting set of $\F$, $S\cap F\ne\emptyset$ for all $F\in\F$. For every $F\in\F$ with $F\cap X=\emptyset$, since $S$ hits $F$ and $S\cap Z=X$, we have $(S\setminus X)\cap(F\setminus Z)\ne\emptyset$. Hence, for all $F'\in\F'$, $(S\setminus X)\cap F'\ne\emptyset$.

       Conversely, let there exists $X\subseteq Z$, such that $I_X$ is a \yes instance of \textsc{Exact Weight $(d-1)$-Hitting Set}, i.e., there exists a hitting set $S\subseteq U\setminus Z$ such that $|S|\le k-|X|$ and $w(S)=W-w(X)$. We claim that $S\cup X$ is a solution for the instance $I$ of \ewdhs. Clearly, $|S\cup X|\le k$ and $w(S\cup X)=W$. We need to show that $S\cup X$ is a hitting set of $\F$. Let $F\setminus Z\in\F'$ for some $F\in\F$. Since $S\cap (F\setminus Z)\ne\emptyset$, $(S\cup X)\cap F\ne\emptyset$. Also, for $F\in\F$ such that $F\setminus Z\notin \F'$, $F\cap X\ne\emptyset$ and hence $(S\cup X)\cap F\ne\emptyset$. Therefore, $(S\cup X)\cap F\ne\emptyset$ for all $F\in\F$.
   \end{proof}

   \textbf{Running time:} First we applied the algorithm in \Cref{th:dHS} which takes $\Oh^\star((d-1+0.25284)^k)$ time, which either returns \no or gives a required hitting set $Z$. Then we run $\mathcal{A}$ on instances $I_X$ of \textsc{Exact Weight $(d-1)$-Hitting Set} corresponding to all subset $X$ of $Z$. So the running time of $\cal A'$ to solve an instance $(U,w,\F,k,W)$ of \ewdhs is $$\Oh^\star((d-1+0.25284)^k)+\sum\limits_{i=0}^{|Z|}\binom{|Z|}{i}\Oh^\star((d-2+0.46558)^{k-i}),$$
   or,
   $$\Oh^\star((d-1+0.46558)^{k}),$$
   since $i=|X|\le |Z|\le k$ the  desired running time for $\mathcal{A}'$ is achieved.
   Since the target weight in every recursive instance is at
most $W$, the quadratic dependence on $W+1$ is inherited
from the algorithm $A$.
   \end{proof}
\begin{proof}[Proof of \Cref{thm:ewdhs}]
If $\emptyset \in \mathcal{F}$, then return \no, since there is no set $S \subseteq U$ such that $S \cap \emptyset \neq \emptyset$. Hence, in what follows, we may assume that $\emptyset \notin \mathcal{F}$.
 We will prove the theorem by induction on $d\ge 2$ (for $d=1$, \ewdhs can be solved in polynomial time).
For $d=2$, let
\[
    A=\{u\in U:\{u\}\in\mathcal{F}\}.
\]
Every hitting set of $\mathcal{F}$ must contain every vertex of $A$.
If $|A|>k$ or $w(A)>W$, we return \no. Otherwise, delete from
$\mathcal{F}$ every set intersecting $A$, remove $A$ from the universe,
and define
\[
    U'=U\setminus A,\qquad
    k'=k-|A|,\qquad
    W'=W-w(A).
\]
Since $\emptyset\notin\mathcal{F}$ and all singleton constraints have now
been handled, every remaining constraint has size exactly two.

Construct a simple graph $G$ with vertex set $U'$ and one edge $uv$ for
each remaining constraint $\{u,v\}$. Duplicate constraints may be
discarded. Vertices that belong to no remaining constraint are retained
as isolated vertices, since they may still be needed to achieve total
weight exactly $W'$. A set $S'\subseteq U'$ is a vertex cover of $G$ if
and only if $A\cup S'$ is a hitting set of the original family. Moreover,
\[
    |A\cup S'|\leq k
    \quad\Longleftrightarrow\quad
    |S'|\leq k',
\]
and
\[
    w(A\cup S')=W
    \quad\Longleftrightarrow\quad
    w(S')=W'.
\]
Therefore, the resulting instance is an instance of
\textsc{Exact Weight Vertex Cover}, and Theorem~\ref{thm:ewvc} gives the required
running time.
The inductive step follows from Lemma~\ref{lem:d-1 to d}.
\end{proof}

\section{Exact Weight Odd Cycle Transversal}\label{app:ewoct}
Lokshtanov, Saurabh, and Sikdar~\cite{DBLP:conf/iwoca/LokshtanovSS09} gave an FPT algorithm for
\textsc{Odd Cycle Transversal} based on reducing the problem to a collection
of $s$-$t$ cut instances. We adapt their characterization to the exact-weight
setting and use \Cref{thm:ewstcut} as the cut subroutine.

Let $(G,w,k,W)$ be an instance of \textsc{Exact Weight Odd Cycle
Transversal}. We first use the algorithm of~\cite{DBLP:conf/iwoca/LokshtanovSS09} to find an odd cycle
transversal $C$ of $G$ of size at most $k$. If no such set exists, then the
instance is a \no instance. Hence, in the following, we assume that such a set
$C$ is given. Since $C$ is an odd cycle transversal, $G-C$ is bipartite; let
$\{A,B\}$ be a bipartition of $G-C$.

We recall the following two lemmas from~\cite{DBLP:conf/iwoca/LokshtanovSS09}.

\begin{lemma}[Lemma 3.2 of~\cite{DBLP:conf/iwoca/LokshtanovSS09}]\label{lemma:oct1}
Let $\{L,R,T\}$ be a partition of $C$. If
$T'\subseteq V(G)\setminus C$ is a set of vertices such that
$G-(T\cup T')$ is bipartite with bipartition $\{V_L,V_R\}$ satisfying
$L\subseteq V_L$ and $R\subseteq V_R$, then in
$G-(C\cup T')$ there are no paths between
\[
A_L \text{ and } B_L,\qquad
B_L \text{ and } B_R,\qquad
B_R \text{ and } A_R,\qquad
A_R \text{ and } A_L,
\]
where
\[
A_L=N_G(L)\cap A,\quad B_L=N_G(L)\cap B,\quad
A_R=N_G(R)\cap A,\quad B_R=N_G(R)\cap B.
\]
\end{lemma}

\begin{lemma}[Lemma 3.3 of~\cite{DBLP:conf/iwoca/LokshtanovSS09}]\label{lemma:oct2}
Let $\{L,R,T\}$ be a partition of $C$ such that $G[L]$ and $G[R]$
are edgeless. If $T'\subseteq V(G)\setminus C$ is such that in
$G-(C\cup T')$ there are no paths between
\[
A_L \text{ and } B_L,\qquad
B_L \text{ and } B_R,\qquad
B_R \text{ and } A_R,\qquad
A_R \text{ and } A_L,
\]
then $G-(T\cup T')$ is bipartite with a bipartition
$\{V_L,V_R\}$ satisfying $L\subseteq V_L$ and $R\subseteq V_R$.
\end{lemma}
\begin{lemma}
If \textsc{Exact Weight $s$-$t$ Cut} can be solved in time
$\mathcal{O}^\star{(2^{\Oh(k^4\log k)}})$, then \textsc{Exact Weight Odd Cycle Transversal}
can be solved in time $\mathcal{O}^\star{(2^{\Oh(k^4\log k)}})$.
\end{lemma}
\begin{proof}
We iterate over all partitions $\{L,R,T\}$ of $C$. The intended meaning is
that $T$ is the intersection of the desired odd cycle transversal with $C$,
while $L$ and $R$ belong to the two sides of a bipartition of the remaining
graph.

For a fixed partition $\{L,R,T\}$, if either $G[L]$ or $G[R]$ contains an
edge, then we discard this partition. We also discard it if $w(T)>W$.
Otherwise, define
\[
A_L=N_G(L)\cap A,\qquad
B_L=N_G(L)\cap B,\qquad
A_R=N_G(R)\cap A,\qquad
B_R=N_G(R)\cap B.
\]

\paragraph{Construction of the cut instance.}
Construct a graph $H$ from $G-C$ by introducing two new vertices $s$ and
$t$. Add an edge from $s$ to every vertex of $A_L\cup B_R$, and add an edge
from every vertex of $A_R\cup B_L$ to $t$.

We ask whether $H$ contains an $s$-$t$ vertex cut $T'$ satisfying
\[
|T'|\leq k-|T|
\qquad\text{and}\qquad
w(T')=W-w(T).
\]
This is an instance of \textsc{Exact Weight $s$-$t$ Cut}.

Observe that $T'\subseteq V(G)\setminus C$ is an $s$-$t$ cut in $H$ if and
only if, in $G-(C\cup T')$, there is no path between any of the pairs
\[
(A_L,B_L),\qquad
(B_L,B_R),\qquad
(B_R,A_R),\qquad
(A_R,A_L).
\]
Indeed, an $s$-$t$ path in $H-T'$ exists precisely when some vertex of
$A_L\cup B_R$ is connected in $G-(C\cup T')$ to some vertex of
$A_R\cup B_L$.

\paragraph{Correctness.}
Suppose first that $(G,w,k,W)$ is a Yes instance, and let $S$ be an odd
cycle transversal such that
\[
|S|\leq k
\qquad\text{and}\qquad
w(S)=W.
\]
Let $\{V_L,V_R\}$ be a bipartition of $G-S$. Define
\[
T=S\cap C,\qquad
L=(C\setminus T)\cap V_L,\qquad
R=(C\setminus T)\cap V_R,
\]
and let
\[
T'=S\setminus C.
\]
Then $\{L,R,T\}$ is one of the partitions considered by the algorithm.
Moreover, $G[L]$ and $G[R]$ are edgeless. By Lemma~\ref{lemma:oct1}, in
$G-(C\cup T')$ none of the four forbidden pairs is connected. Therefore,
$T'$ is an $s$-$t$ cut in $H$. Furthermore,
\[
|T'|=|S|-|T|\leq k-|T|
\]
and
\[
w(T')=w(S)-w(T)=W-w(T).
\]
Hence, the corresponding \textsc{Exact Weight $s$-$t$ Cut} instance is a
\yes instance.

Conversely, suppose that for some partition $\{L,R,T\}$, the corresponding
\textsc{Exact Weight $s$-$t$ Cut} instance is a Yes instance, and let $T'$
be a corresponding cut. Then
\[
|T'|\leq k-|T|
\qquad\text{and}\qquad
w(T')=W-w(T).
\]
Since $T'$ is an $s$-$t$ cut in $H$, none of the four forbidden pairs is
connected in $G-(C\cup T')$. Since we only consider partitions for which
$G[L]$ and $G[R]$ are edgeless, Lemma~\ref{lemma:oct2} implies that
\[
G-(T\cup T')
\]
is bipartite. Thus, $T\cup T'$ is an odd cycle transversal of $G$.
Moreover, since $T\subseteq C$ and $T'\subseteq V(G)\setminus C$,
\[
|T\cup T'|
=|T|+|T'|
\leq k
\]
and
\[
w(T\cup T')
=w(T)+w(T')
=W.
\]
Therefore, $(G,w,k,W)$ is a Yes instance.
\end{proof}
\paragraph{Running time.}
Since $|C|\leq k$, there are at most
\[
3^{|C|}\leq 3^k
\]
partitions $\{L,R,T\}$ of $C$. For every fixed partition, the corresponding
instance of \textsc{Exact Weight $s$-$t$ Cut} has parameter
$k-|T|\leq k$. Therefore, by \Cref{thm:ewstcut}, each such instance can be solved in
time
\[
\Oh^\star\!\left(2^{\Oh(k^4\log k)}\right).
\]
Hence, the total running time is
\[
\Oh^\star\!\left(
3^k\cdot 2^{\Oh(k^4\log k)}
\right)
=
\Oh^\star\!\left(
2^{\Oh(k^4\log k)}
\right).
\]
Since the target weight of each cut instance is at most
$W$, the quadratic dependence on $W+1$ is inherited
from the algorithm in Theorem~\ref{thm:ewstcut}. The initial computation of an odd cycle transversal $C$ is FPT and is
dominated by the above running time. This proves \Cref{thm:ewoctr}.

 \section{Proof of \Cref{lem:ewfvsiterate}}
 \begin{proof}
  Let $(G,w,k,W,X)$ be an instance of \df and $\mathcal{A}$ be an algorithm running on $(G,w,k,W,X)$ in time $\Oh^\star(16^k)$ and solves \df. We will give an algorithm, namely $\mathcal{A}'$, for EWFVS using the algorithm $\mathcal{A}$ for \df. Let $(G,w,k,W)$ be an instance of EWFVS. We can find a feedback vertex set of $G$ of size at most $k$ in time $\mathcal{O}^\star(3.460^k)$ using the algorithm in \Cref{th:unweightedfvsalgo}. If it returns \no, then $\mathcal{A}'$ on the input $(G,w,k,W)$ returns \no since no feedback vertex set of size at most $k$ implies no feedback vertex set of size at most $k$ and weight exactly $W$. Otherwise, the algorithm in \Cref{th:unweightedfvsalgo} returns a feedback vertex set $Z$ of $G$ of size at most $k$. We know that if EWFVS is a \yes instance, then the solution must intersect $Z$ at some subset of $Z$. Let $X \subseteq Z$ be the subset of $Z$ that does not go to the solution of EWFVS. In our algorithm, we guess a subset $X\subseteq Z$ satisfying, $w(Z\setminus X)\leq W$ and we run the algorithm $\mathcal{A}$ on $(G',w,k',W',X)$, where $G'=G-(Z\setminus X)$, $k'=k-|Z\setminus X|$, $W'=W-w(Z\setminus X)$. Now, $\mathcal{A}'$ on $(G,w,k,W)$ returns \yes if and only if there exists some $X\subseteq Z$ for which $\mathcal{A}$ on $(G',w,k',W',X)$ returns \yes. More precisely, we prove the following claim.
   \begin{claim}
       $(G,w,k,W)$ is a \yes instance of EWFVS if and only if there exists some $X\subseteq Z$ such that $(G',w,k',W',X)$ is a \yes instance of \df.
   \end{claim}
   \begin{proof}
       For the forward direction, let $(G,w,k,W)$ be a \yes instance of EWFVS and $S$ be a feedback vertex set of $G$ such that $|S|\le k$ and $w(S)=W$. Let $X=Z\setminus S$. Then $(G',w,k',W',X)$, where $G'=G-(Z\cap S)$, $k'=k-|Z\cap S|$, and $W'=W-w(Z\cap S)$ is a \yes instance of \df with $S\setminus(Z\cap S)\subseteq V(G')\setminus X$ as a solution.

       For the converse part, let $(G',w,k',W',X)$ is a \yes instance of \df for some set $X\subseteq Z$, where $G'=G-(Z\setminus X)$, $k'=k-|Z\setminus X|$, and $W'=W-w(Z\setminus X)$, i.e., there exists a feedback vertex set $S$ of $G'$ of size at most $k'$ and weight exactly $W'$. Then $S\cup(Z\setminus X)$ is a solution to the instance $(G,w,k,W)$ of EWFVS because $G'-S=G-(S\cup(Z\setminus X))$ and $S$ is a feedback vertex set of $G'$.
   \end{proof}
\noindent
\noindent{\bf Running time.}
First, we apply the algorithm in \Cref{th:unweightedfvsalgo}, which takes
$\Oh^\star(3.460^k)$ time. We then run $\mathcal{A}$ on the DEWFVS
instances corresponding to all subsets $X\subseteq Z$. For a fixed
$X\subseteq Z$, the parameter of the corresponding DEWFVS instance is
\[
k'=k-|Z\setminus X|=k-|Z|+|X|.
\]
Therefore, letting $i=|X|$, the total running time is
\[
\Oh^\star(3.460^k)
+
\sum_{i=0}^{|Z|}
\binom{|Z|}{i}
\Oh^\star\!\left(16^{\,k-|Z|+i}\right).
\]
Since $|Z|\leq k$, we have
\[
16^{k-|Z|}17^{|Z|}
\leq 17^k.
\]
Hence, the running time of $\mathcal{A}'$ is
$\Oh^\star(17^k)$, as desired.

\end{proof}

\section{Proof of \Cref{lem:equivalence annotated}}
\begin{proof}
Suppose $I_d$ is a \yes instance of \df.
Then there exists a feedback vertex set $S\subseteq V(G)\setminus X$
with $|S|\le k$ and $w(S)=W$.
Since $L(v)=\{v\}$ for all $v$, the tuple $(S,S)$ is a solution to $I$.

Conversely, suppose $I$ is a \yes instance of \ad and let $(S,S')$ be a solution.
Because $L(v)=\{v\}$ and $\mathcal{F}=\emptyset$,
the condition $S'\cap L(v)\neq\emptyset$ for all $v\in S$ implies $S\subseteq S'$.
Hence $S'$ is a feedback vertex set of $G$ with $|S'|\le k$ and $w(S')=W$.
Therefore, $I_d$ is a \yes instance of \df.
\end{proof}

\section{Safeness of \Cref{red:degreeone,red:degreetwo,red:cycle} and \Cref{br:degreeatmostone,br:degreetwoparent,br:star}}\label{app:safeness of red rule ewfvs}

\begin{lemma}\label{lem:red:degreeone}
\Cref{red:degreeone} is safe.
\end{lemma}
\begin{proof}
We first verify that $I'$ is a valid instance of \ad.
Since $V(G-v)\setminus X \subseteq V(G)\setminus X$,
properties \hyperref[prop:one]{P1} and \hyperref[prop:two]{P2} follow immediately.
As $L'$ is the restriction of $L$,
disjointness of lists (\hyperref[prop:three]{P3}) is preserved.
Since $\mathcal{F}$ is unchanged, \hyperref[prop:four]{P4} holds.
Finally, because $L(u)\cap F=\emptyset$ for all $u\in V(G)\setminus X$ and $F\in\mathcal{F}$,
the same holds for $L'$ (\hyperref[prop:five]{P5}). We now prove equivalence.

\smallskip
\noindent
($\Rightarrow$)
Let $(S,S')$ be a solution to $I$.
If $v\notin S$, then $(S,S')$ is also a solution to $I'$.
If $v\in S$, let $\hat S = S\setminus\{v\}$.
Since $v$ is not contained in any cycle, $\hat S$ is a feedback vertex set of $G'$.
All constraints on $S'$ remain valid.
Thus $(\hat S,S')$ is a solution to $I'$.

\smallskip
\noindent
($\Leftarrow$)
Let $(S,S')$ be a solution to $I'$.
Because $\deg_G(v)\le 1$, vertex $v$ lies on no cycle of $G$.
Hence $S$ is also a feedback vertex set of $G$.
All constraints on $S'$ remain unchanged.
Thus $(S,S')$ is a solution to $I$.
\end{proof}
\begin{lemma}\label{lem:red:degreetwo}
\Cref{red:degreetwo} is safe.
\end{lemma}
\begin{proof}
Since $G-X$ is a forest, suppressing $v$ preserves acyclicity of $G'-X$.
Hence, $X$ is a feedback vertex set of $G'$.

Since $V(G')\setminus X \subseteq V(G)\setminus X$,
properties \hyperref[prop:one]{P1} and \hyperref[prop:two]{P2} hold immediately.
Disjointness of lists (\hyperref[prop:three]{P3}) is preserved because
$L'(u)=L(u)\cup L(v)$ and $L(u),L(v)$ were disjoint from all other lists.
As $\mathcal{F}$ is unchanged, (\hyperref[prop:four]{P4}) holds.
Property (\hyperref[prop:five]{P5}) follows since both $L(u)$ and $L(v)$ were disjoint from every $F\in\mathcal{F}$.

\smallskip
\noindent
($\Rightarrow$)
Let $(S,S')$ be a solution to $I$. Now we have two cases.
\begin{itemize}

    \item If $v\in S$, define $\hat S=(S\setminus\{v\})\cup\{u\}$. Then $G'-\hat S$ is a subgraph of $G-S$, hence acyclic. Since $S'\cap L(v)\neq\emptyset$, we have $S'\cap L'(u)\neq\emptyset$. Thus $(\hat S,S')$ is a solution to $I'$.

    \item If $v\notin S$, then $G'-S$ is acyclic. Suppose otherwise that
$G'-S$ contains a cycle $C$. If $C$ does not contain the newly added
edge $uv'$, then $C$ is also a cycle in $G-S$, a contradiction.
Otherwise, replacing the newly added edge $uv'$ in $C$ by the path
$u-v-v'$ yields a cycle in $G-S$, again a contradiction. Thus the same
tuple $(S,S')$ is a solution to $I'$.
\end{itemize}

\smallskip
\noindent
($\Leftarrow$) Let $(S,S')$ be a solution to $I'$. Now we have two cases.
\begin{itemize}

    \item If $u\in S$. Also, $S'\cap L'(u)\ne\emptyset$, i.e., $S'\cap (L(u)\cup L(v))\ne\emptyset$.
 \begin{itemize}
     \item If $S'\cap L(u)\ne\emptyset$, then $(S,S')$ itself is a solution to $I$.
     \item If $S'\cap L(u)=\emptyset$, then $(\hat{S},S')$, where $\hat{S}=(S\setminus\{u\})\cup\{v\}$ is a solution to $I$.
 \end{itemize}

      \item If $u\notin S$, then $(S,S')$ itself is a solution to $I$.
Indeed, if $G-S$ contains a cycle $C$ not containing $v$, then $C$ is
also a cycle in $G'-S$. If $C$ contains $v$, then it contains the path
$u-v-v'$, and replacing this path by the newly added edge $uv'$ yields
a cycle in $G'-S$, a contradiction.
\end{itemize}

\end{proof}

\begin{lemma}\label{lem:red:cycle}
\Cref{red:cycle} is safe.
\end{lemma}
\begin{proof}
Since $V(G')\setminus X \subseteq V(G)\setminus X$ and
$L'$ is a restriction of $L$,
properties \hyperref[prop:one]{P1}–\hyperref[prop:three]{P3} hold. \hyperref[prop:four]{P4} holds because $L(u)$ was disjoint from every set in $\mathcal{F}$. \hyperref[prop:five]{P5} follows since all lists were disjoint from $\mathcal{F}$
and remain disjoint after adding $L(u)$ as a new set.

\smallskip
\noindent
($\Rightarrow$)
Let $(S,S')$ be a solution to $I$.
\begin{itemize}

    \item If $u\in S$, let $\hat S=S\setminus\{u\}$. Since $G'-\hat S = G-S$, $\hat S$ is a feedback vertex set of $G'$. Because $S'\cap L(u)\neq\emptyset$, $S'\cap F\ne\emptyset$ for all $F\in\mathcal{F}'$. Hence, $(\hat{S},S')$ is a solution to $I'$.

    \item Since $G[X\cup\{u\}]$ contains a cycle, $u\notin S$ is not a possible case.

\end{itemize}
\smallskip
\noindent
($\Leftarrow$)
Let $(S,S')$ be a solution to $I'$.
Then $S\cup\{u\}$ is a feedback vertex set of $G$. Thus $(S\cup\{u\},S')$ is a solution to $I$.
\end{proof}
We now prove the safeness of the branching rules. For the sake of
notational convenience, for each branching rule, $I_1, I_2, \ldots$
denote the resulting instances in the order in which they are listed
in the statement of the branching rule.
\begin{lemma}\label{lem:br:degreeatmostone}
    \Cref{br:degreeatmostone} is safe.
\end{lemma}

\begin{proof}
Compatibility of $I_1$ follows as in \Cref{red:cycle}. For $I_2$, since $V(G)\setminus(X\cup\{u\})\subseteq V(G)\setminus X$, $L^2$ is a restriction of $L$, and $\mathcal{F}$ is unchanged, compatibility holds immediately.
We now prove equivalence.

\medskip
\noindent
$(\Rightarrow)$
Let $(S,S')$ be a solution to $I$.
\begin{itemize}
    \item If $u\in S$, then
$S\setminus\{u\}$ is a feedback vertex set of $G-u$,
and since $S'\cap L(u)\neq\emptyset$,
all conditions for $I_1$ are satisfied.
Hence $(S\setminus\{u\},S')$ is a solution to $I_1$.

    \item If $u\notin S$, then $S\subseteq V(G)\setminus(X\cup\{u\})$
and $S$ is a feedback vertex set of $G$.
(This case is only possible because $G[X\cup\{u\}]$ is acyclic.) Thus $(S,S')$ is a solution to $I_2$.

\end{itemize}

\medskip
\noindent
$(\Leftarrow)$
Let either $I_1$ or $I_2$ be a \yes instance.
\begin{itemize}

    \item If $I_1$ is a \yes instance with solution $(S,S')$,
then $S\cup\{u\}$ is a feedback vertex set of $G$,
and since $S'$ hits $L(u)$ and all sets of $\mathcal{F}$,
$(S\cup\{u\},S')$ is a solution to $I$.

    \item If $I_2$ is a \yes instance with solution $(S,S')$,
then $S\subseteq V(G)\setminus X$ is already a feedback
vertex set of $G$, and $(S,S')$ is a solution to $I$.
\end{itemize}
\end{proof}
\begin{lemma}\label{lem:br:degreetwoparent}
    \Cref{br:degreetwoparent} is safe.
\end{lemma}

\begin{proof}[Case 1]
Compatibility of $I_1$ and $I_2$ follows as in
\Cref{red:cycle}, since each branch deletes one vertex
and adds the corresponding $L(\cdot)$ to $\mathcal{F}$. Now, we show the equivalence.

\medskip
\noindent
($\Rightarrow$) Let $(S,S')$ be a solution of $I$.
\begin{itemize}
    \item If $u\in S$, then $S\setminus\{u\}\subseteq V(G-u)\setminus X$ is a feedback vertex set of $G-u$ because $G-S=(G-u)-(S\setminus\{u\})$ and $S$ is a feedback vertex set of $G$. Since $S'\cap L(u)\ne \emptyset$, $S'\cap F\ne\emptyset$ for all $F\in\F'=\F\cup \{L(u)\}$. Hence, $(S\setminus \{u\},S')$ is a solution to $I_1$.
    \item Similarly, if $p(u)\in S$, then $(S\setminus\{p(u)\},S')$ is a solution to $I_2$.
     \item Finally, suppose that neither $u$ nor $p(u)$ belongs to $S$. This case is not possible because $G[X\cup\{u,p(u)\}]$ contains a cycle.
\end{itemize}
($\Leftarrow$) Now, let either $I_1$ or $I_2$ be a \yes instance.
\begin{itemize}
    \item Let $I_1$ is a \yes instance and $(S,S')$ be a solution to $I_1$. Then, $(S\cup\{u\},S')$ is a solution to the instance $I$; Since $(G-u)-S=G-(S\cup\{u\})$, $G-(S\cup\{u\})$ is acyclic. Also, $S'\cap L(u)\ne \emptyset$.
    \item Let $I_2$ is a \yes instance and $(S,S')$ be a solution to $I_2$. Then $(S\cup \{p(u)\},S')$ is a solution to $I$ which can be seen using similar arguments as in the above case.
\end{itemize}
\end{proof}

\begin{proof}[Case 2]
Compatibility of $I_1$ and $I_2$ can be shown using the same arguments as in \Cref{red:cycle}. Since $V(G)\setminus(X\cup\{u,p(u)\})\subseteq V(G)\setminus X$, $L^3$ is a restriction of $L$ to $V(G)\setminus(X\cup\{u,p(u)\})$, and $\F$ is unchanged, $I_d^3$ and $(U,w',L^3,\F)$ are compatible.

Now we proceed on to showing that $I$ is a \yes instance of \ad if and only if either of $I_1$, $I_2$, or $I_3$ is a \yes instance of \ad.

\medskip
\noindent
($\Rightarrow$) Let $(S,S')$ be a solution to $I$.
\begin{itemize}
    \item If $u \in S$, then $G-S=(G-u)-(S\setminus\{u\})$, and hence $S\setminus\{u\}$ is a feedback vertex set of $G-u$. Also $S'\cap L(u)\ne\emptyset$, hence $(S\setminus\{u\},S')$ is a solution to $I_1$.

    \item Similarly, if $p(u) \in S$, then $I_2$ is a \yes-instance.

    \item Let $u,p(u)\notin S$. Then $S\subseteq V(G)\setminus(X\cup\{u,p(u)\})$ is a feedback vertex of $G$. This case is only possible because $G[X\cup\{u,p(u)\}]$ is acyclic. Here, $(S,S')$ itself is a solution for $I_3$.
\end{itemize}
\medskip
\noindent
($\Leftarrow$) Let either of the instances $I_1$, $I_2$, or $I_3$ be a \yes instance.
\begin{itemize}
    \item Let $I_1$ is a \yes instance and $(S,S')$ be a solution. $(S\cup\{u\},S')$ is a solution for $I$; since $G-(S\cup\{u\})=(G-u)-S$, $S\cup\{u\}$ is a feedback vertex set of $G$. Also, $S'\cap L(u)\ne\emptyset$.

    \item Let $I_2$ is a \yes instance, then by a similar argument as above, $I$ is a \yes instance.

    \item Let $I_3$ is a \yes instance and $(S,S')$ be a solution. $(S,S')$ is a solution to $I$; the set $S\subseteq V(G)\setminus(X\cup\{u,p(u)\})\subseteq V(G)\setminus X$ is a feedback vertex set of $G$. This case is only possible because $G[X\cup\{u,p(u)\}]$ is acyclic.
\end{itemize}
\end{proof}
\begin{lemma}\label{lem:br:final1}
    \Cref{br:star} is safe.
\end{lemma}

\begin{proof}[Case 1]
Compatibility of $I_1$, $I_2$, and $I_3$ can be shown using the same arguments as in \Cref{red:cycle}.

Now we proceed to showing the equivalence.

\medskip
\noindent
($\Rightarrow$) Let $(S,S')$ be a solution for the instance $I$.
\begin{itemize}
    \item If $u_1\in S$, then $S\setminus\{u_1\}\subseteq V(G-u_1)\setminus X$ is a feedback vertex set of $G-u_1$ because $G-S=(G-u_1)-(S\setminus\{u_1\})$.
    Since, $S'\cap L(u_1)\ne \emptyset$ because $u_1\in S$ and hence $S'\cap F\ne\emptyset$ for all $F\in\F'=\F\cup \{L(u_1)\}$. Hence, $(S\setminus \{u_1\},S')$ is a solution to the instance $I_1$.

    \item Similarly, if $u_2 \in S$, then $(S \setminus \{u_2\}, S')$ is a solution to the instance $I_2$, by an argument analogous to the one above. The same reasoning applies in the case $u \in S$.

     \item Finally, suppose that none of $u_1,u_2$, or $u$ belongs to $S$. We claim that this case is impossible. Indeed, in this situation, the graph $G[X\cup\{u_1,u_2,u\}]$, which contains a cycle, is a subgraph of $G-S$. This contradicts the assumption that $S$ is a feedback vertex set of $G$. Hence, this case cannot occur.

   \end{itemize}
   \medskip
   \noindent
    ($\Leftarrow$) Let either of the instances $I_1$, $I_2$, or $I_3$ is a \yes instance. We will show that $I$ is a \yes instance.
\begin{itemize}
    \item Let $I_1$ is a \yes instance and $(S,S')$ be a solution. Then $(S\cup\{u_1\},S')$ is a solution for $I$; since $G-(S\cup\{u_1\})=(G-u_1)-S$, $S\cup\{u_1\}$ is a feedback vertex set of $G$. Now $S'\cap L^1(s)\ne\emptyset$ for all $s\in S$ and $S'\cap F\ne\emptyset$ for all $F\in\F^1=\F\cup \{L(u_1)\}$, it follows that $S'\cap L(s)\ne\emptyset$ for all $s\in S\cup\{u_1\}$, and $S'\cap F\ne\emptyset$ for all $F\in\F$.

    \item Let $I_2$/$I_3$ is a \yes instance, then by a similar argument as above, $I$ is a \yes instance.
\end{itemize}
\end{proof}

\begin{proof}[Case 2]
Compatibility of $I_1$, $I_2$, and $I_3$ can be shown using the same arguments as in \Cref{red:cycle}. Since $V(G)\setminus(X\cup\{u_1,u_2,u\})\subseteq V(G)\setminus X$, $L^4$ is a restriction of $L$ on $V(G)\setminus(X\cup\{u_1,u_2,u\})$, and $\F$ is unchanged, $I_d^4$ is compatible with $(U,w',L^4,\mathcal{F})$.

Now we proceed to showing the equivalence.

\medskip
\noindent
($\Rightarrow$) Let $(S,S')$ be a solution for the instance $I$.
\begin{itemize}
    \item If $u_1\in S$, then $S\setminus\{u_1\}\subseteq V(G-u_1)\setminus X$ is a feedback vertex set of $G-u_1$ because $G-S=(G-u_1)-(S\setminus\{u_1\})$. Since, $S'\cap L(u_1)\ne \emptyset$ because $u_1\in S$ and hence $S'\cap F\ne\emptyset$ for all $F\in\F'=\F\cup \{L(u_1)\}$. Therefore, $(S\setminus \{u_1\},S')$ is a solution to $I_1$.

    \item Similarly, if $u_2 \in S$, then $(S \setminus \{u_2\}, S')$ is a solution to $I_2$, by an argument analogous to the one above. The same reasoning applies in the case $u \in S$. In this case, $I_3$ will be a \yes instance.

     \item Finally, suppose that none of $u_1,u_2$, or $u$ belongs to $S$. Then $S\subseteq V(G)\setminus(X\cup\{u_1,u_2,u\})$ is a feedback vertex set of $G$. This case is only possible because $G[X\cup\{u_1,u_2,u\}]$ is acyclic. Also, $S'\cap L^4(s)\ne\emptyset$ for all $s\in S\subseteq V(G)\setminus(X\cup\{u_2,u_1,u\})$ and $S'\cap F\ne\emptyset$ for all $F\in\F$. Hence $(S,S')$ is a solution to $I_4$.
   \end{itemize}

    \medskip
    \noindent
    ($\Leftarrow$) Let either of the instances $I_1$, $I_2$, $I_3$, or $I_4$ is a \yes instance. We will show that $I$ is a \yes instance.
\begin{itemize}
    \item Let $I_1$ is a \yes instance and $(S,S')$ be a solution. Then $(S\cup\{u_1\},S')$ is a solution for $I$; since $G-(S\cup\{u_1\})=(G-u_1)-S$, $S\cup\{u_1\}$ is a feedback vertex set of $G$. Now $S'\cap L^1(s)\ne\emptyset$ for all $s\in S$ and $S'\cap F\ne\emptyset$ for all $F\in\F^1=\F\cup \{L(u_1)\}$, it follows that $S'\cap L(s)\ne\emptyset$ for all $s\in S\cup\{u_1\}$, and $S'\cap F\ne\emptyset$ for all $F\in\F$.

    \item Let $I_2$/$I_3$ is a \yes instance, then by a similar argument as above, $I$ is a \yes instance.

    \item Let $I_4$ is a \yes instance and $(S,S')$ be a solution. Here $S\subseteq V(G)\setminus(X\cup\{u_1,u_2,u\})\subseteq V(G)\setminus X$ is a feedback vertex set of $G$. This is possible because $G[X\cup\{u_1,u_2,u\}]$ is acyclic. Also, $S'\cap L(s)\ne\emptyset$ for all $s\in S$ and $S'\cap F\ne\emptyset$ for all $F\in\F$, therefore $(S,S')$ itself is a solution to $I$.
\end{itemize}
\end{proof}

\section{Proof of \Cref{lem:emptygraph}}

\begin{proof}
 Let $(I_d,U,w',L,\mathcal{F})$, where $I_d=(G,w,k,W,X)$ be an instance of \ad such that \Cref{red:degreeone}, \ref{red:degreetwo}, and \ref{red:cycle} are not applicable, then by \Cref{lem:rrdone}
    \begin{enumerate}
        \item $\delta(G)\ge 2$,\label{point:1}
        \item if $u,v\in V(G)\setminus X$ such that $\text{deg}_{G}(u)=\text{deg}_{G}(v)=2$, then $uv\notin E(G)$,\label{point:2}
        \item for every $u\in V(G)\setminus X$ and every connected component $C$
of $G[X]$, there is at most one edge between $u$ and $C$.\label{point:3}
    \end{enumerate}
We will refer to the above three points by (\ref{point:1}), (\ref{point:2}), and (\ref{point:3}).

Since the domain of the function $L$ is $V(G)\setminus X$, it suffices to show that $V(G)\setminus X=\emptyset$. For the sake of contradiction, let $V(G)\setminus X\ne\emptyset$, i.e., there exists a tree $T$ in $G-X$ (because $X$ is a feedback vertex set of $G$).
\begin{itemize}
    \item If $T=(\{u\},\emptyset)$, then all edges incident with $u$ have their other
endpoint in $X$. Since $\delta(G)\geq 2$, there are at least two such edges.
By (\ref{point:3}), their endpoints lie in distinct connected components of $G[X]$.
Hence, $u$ has at least two neighbors in $X$, and \Cref{br:degreeatmostone} applies to $I$, a contradiction

    \item If $T$ contains more than one vertex, let $u\in V(T)$ be a leaf in $T.$ Since $\delta(G)\ge 2$, $u$ has at least one neighbor in $X$.
    \begin{itemize}
        \item If there are more than one neighbor of $u$ in $X$, then by (\ref{point:3}), all neighbors of $u$ lies in different connected components of $G[X]$, but then \Cref{br:degreeatmostone} applies to $I$ which is a contradiction to the assumption that none of the branching rules applies.
        \item If $u$ has a unique neighbor, say $u_1$, in $X$, then by (\ref{point:3}), there is
exactly one edge between $u$ and $u_1$. Since $u$ is a leaf of $T$,
$\deg_G(u)=2$.
        \begin{itemize}
        \item If $p(u)$ is the unique neighbor of $u$ in $G-X$ and
$\deg_{G-X}(p(u))=1$, then, by (\ref{point:3}), there is at most one edge between
$p(u)$ and each connected component of $G[X]$. Since $\delta(G)\geq 2$,
$p(u)$ has at least one edge to $X$. If it has at least two such edges,
their endpoints lie in distinct connected components of $G[X]$, and
\Cref{br:degreeatmostone} is applicable, a contradiction to the assumption that
none of the branching rules applies to $I$. Hence, $p(u)$ has exactly one
edge to $X$. Thus, $\{up(u)\}=E(T)$ and
$\deg_G(u)=2=\deg_G(p(u))$, contradicting (\ref{point:2}).

            \item If $p(u)$ is the unique neighbor of $u$ in $G-X$ and $\text{deg}_{G-X}(p(u))=2$, then by (\ref{point:2}), $p(u)$ must have a neighbor in $X$. If $G[X\cup\{u,p(u)\}]$ has a cycle, \Cref{br:degreetwoparent} (Case 1) is applicable; otherwise, \Cref{br:degreetwoparent} (Case 2) is applicable, which is a contradiction to the assumption that none of the branching rules apply to $I$.
            \item If $p(u)$ is the unique neighbor of $u$ in $G-X$ and $\text{deg}_{G-X}(p(u))\ge3$. Choose a vertex $v$ of maximum depth among the vertices of $T$ of
degree at least three. Then $v$ has at least two children. If one
of its children is not a leaf, a deepest leaf below that child has
a parent of degree two in $G-X$, so \Cref{br:degreetwoparent}
applies. Otherwise, the subtree rooted at $v$ is a star, and
\Cref{br:star} applies. In either case we obtain a contradiction.
        \end{itemize}
    \end{itemize}
\end{itemize}
Hence, we conclude that $V(G)\setminus X=\emptyset$.
\end{proof}

\section{Proof of \Cref{lem:hittingsubsetsum}}
\label{app:lem:hittingsubsetsum}

Let
\[
    I=(I_d,U,w',\Phi,\mathcal{F})
\]
be a leaf instance produced by the algorithm, where
$I_d=(G[X],w,k,W,X)$. By Lemma~\ref{lem:emptygraph},
$V(G)\setminus X=\emptyset$, the list function has empty domain, and
$G[X]$ is acyclic. Hence, the structural part of the solution is already
satisfied by taking $S=\emptyset$. The leaf instance is therefore a
Yes-instance if and only if there exists $S'\subseteq U$ such that
\[
    |S'|\leq k,\qquad w'(S')=W,\qquad
    S'\cap F\neq\emptyset
    \quad\text{for every }F\in\mathcal{F}.
\]

Recall that $U$ and $w'$ remain fixed throughout the recursive
algorithm. Every member of $\mathcal{F}$ is a list recorded when a
structural vertex is selected for deletion, and hence must be hit by
$S'$. By compatibility, these lists are pairwise disjoint. Vertices of
$U$ that do not belong to any member of $\mathcal{F}$ remain optional
and may still be selected to attain weight exactly $W$.

If $\emptyset\in\mathcal{F}$, we return \no, since no set can hit the empty set. Let $\mathcal{F}=\{F_1,\ldots,F_m\}$ and define
\[
    F_{m+1}=U\setminus\bigcup_{j=1}^{m}F_j.
\]
Order the elements of $U$ so that the elements of $F_i$ precede those
of $F_j$ whenever $i<j$. Thus, $F_{m+1}$ is the final optional block.
The resulting problem is a disjoint hitting-set variant of
\textsc{Subset Sum}, which we solve by dynamic programming. For
notational convenience, throughout the dynamic program we write $w$
for $w'$ and $S$ for $S'$.

We now define the states of the dynamic programming algorithm. We store 0/1 value for $\mathsf{HS}[i,k',W',b]$, where $i$ is the $i$-th element of $U$, $k' \in \{0,\ldots,k\}$, $W'\le W$, and $b\in \{0,1\}$ such that
\begin{itemize}
  \item $\mathsf{HS}[i,k',W',1] = 1$ if and only if the following holds:
  Let $i\in F_j$. Then, there exists a subset $S \subseteq[i]$ such that $|S| \le k'$, $w(S) = W'$, and for all $j' \leq j$, $S \cap F_{j'} \neq \emptyset$.
  \item $\mathsf{HS}[i,k',W',0] = 1$ if and only if the following holds:
  Let $i\in F_j$. Then, there exists a subset $S \subseteq [i]$ such that $|S| \le k'$, $w(S) = W'$, $S \cap F_j = \emptyset$, and for all $j' < j$, $S \cap F_{j'} \neq \emptyset$.
\end{itemize}
Initialize, for every $k'\in\{0,\ldots,k\}$, as follows:
\begin{enumerate}
    \item $\mathsf{HS}[1,k',W',1]=1
\text{ if and only if }
k'\geq 1 \text{ and } W'=w(1),$
    \item $\mathsf{HS}[1,k',W',0]=1
\text{ if and only if }
W'=0.$
\end{enumerate}
All other entries are initialized to $0$.
We interpret any state with $k'<0$ or $W'<0$ as $0$. Now, for $i\ge 2$, we fill the DP table as follows.
\begin{equation*}
\mathsf{HS}[i,k',W',0]=
    \begin{cases}
        \mathsf{HS}[i-1,k',W',1], & \text{ if $i\in F_j$ is the first element of $F_j$}\\[1ex]
        \mathsf{HS}[i-1,k',W',0], & \text{ if $i\in F_j$ is not the first element of $F_j$}
    \end{cases}
\end{equation*}
and
\begin{equation*}
\mathsf{HS}[i,k',W',1]=
    \begin{cases}
        \mathsf{HS}[i-1,k'-1,W'-w(i),1], & \text{ if $i\in F_j$ is the first element of $F_j$}\\[1ex]
        \mathsf{HS}[i-1,k'-1,W'-w(i),0]\vee\\
        \mathsf{HS}[i-1,k'-1,W'-w(i),1]\vee & \text{ if $i\in F_j$ is not the first element of $F_j$}\\
    \mathsf{HS}[i-1,k',W',1]
    \end{cases}
\end{equation*}
where, $``\vee"$ is the logical ``OR'' operator. We return $\mathsf{HS}[|U|,k,W,0]\vee \mathsf{HS}[|U|,k,W,1]$ if $F_{m+1}\neq \emptyset$ and return $\mathsf{HS}[|U|,k,W,1]$, otherwise.

Recall that throughout this proof, we write $w$ for the fixed weight
function $w':U\to\mathbb N$.
\begin{proof}
    We prove by induction on $i$ that the dynamic programming table correctly realizes the above DP state.\\
\textbf{Base Case:} For the first element $1\in U$, for every
$k'\in\{0,\ldots,k\}$, we have
\[
\mathsf{HS}[1,k',W',1]=1
\text{ if and only if }
k'\geq 1 \text{ and } W'=w(1),
\]
since hitting $F_1$ using the first element requires selecting it.
Similarly,
\[
\mathsf{HS}[1,k',W',0]=1
\text{ if and only if }
W'=0,
\]
corresponding to not selecting the first element.\\
\textbf{Inductive Step:} We now show that the DP state $\mathsf{HS}[i,k',W',b]$ is true using the induction hypothesis that the DP state $\mathsf{HS}[i-1,k'',W'',b']$ is true.
\begin{itemize}
    \item \textbf{Case 1:} $i$ is the first element of $F_j$ (which means $i-1\in F_{j-1}$).

    We first show that the state $\mathsf{HS}[i,k',W',0]$ is set to 1 if and only if there exists a set $S\subseteq [i]$ such that $|S|\le k'$, $w(S)=W'$, $S\cap F_j=\emptyset$, and for all $j'< j$, $S\cap F_{j'}\ne\emptyset$. Then, we show that $\mathsf{HS}[i,k',W',1]$ is set to 1 if and only if there exists a set $S\subseteq [i]$ such that $|S|\le k'$, $w(S)=W'$, and for all $j'\le j$, $S\cap F_{j'}\ne\emptyset$.
    \begin{itemize}
        \item Let $\mathsf{HS}[i,k',W',0]$ is set to 1, then by the recurrence relation $\mathsf{HS}[i-1,k',W',1]=1$. Now, by induction hypothesis $\mathsf{HS}[i-1,k',W',1]=1$ means that there exists a set $S\subseteq[i-1]$ such that $|S|\le k'$, $w(S)=W'$, and for all $j'< j, S\cap F_{j'}\ne \emptyset$. Since $S\subseteq[i-1]$, $S\subseteq[i]$. Also, $i\notin S$ and $a\notin F_j$ for all $a\le i-1$. Therefore, the same set $S\subseteq [i]$ is such that $|S|\le k'$, $w(S)=W'$, $S\cap F_j=\emptyset$, and for all $j'<j,S\cap F_{j'}\ne \emptyset$.

        Conversely, let us suppose that there exists a set $S\subseteq [i]$ such that $|S|\le k'$, $w(S)=W'$, $S\cap F_j=\emptyset$, and for all $j'< j$, $S\cap F_{j'}\ne\emptyset$. Since $S\cap F_j=\emptyset$, $i\notin S$, which means $S\subseteq[i-1]$, therefore, by induction hypothesis $\mathsf{HS}[i-1,k',W',1]=1$ where the same set $S$ is the evidence. Hence, by the recurrence definition $\mathsf{HS}[i,k',W',0]$ is set to 1.

        \item Let $\mathsf{HS}[i,k',W',1]$ is set to 1, then by the recurrence relation, $\mathsf{HS}[i-1,k'-1,W'-w(i),1]=1$. By induction hypothesis $\mathsf{HS}[i-1,k'-1,W'-w(i),1]=1$ means that there exists a set $S\subseteq[i-1]$ such that $|S|\le k'-1$, $w(S)=W'-w(i)$, and for all $j'\le j-1, S\cap F_{j'}\ne \emptyset$. Then $S\cup\{i\}\subseteq [i]$ is such that $|S\cup\{i\}|\le k'$, $w(S\cup\{i\})=W'$, and for all $j'\le j, S\cap F_{j'}\ne \emptyset$.

        Conversely, let there exists a set $S\subseteq [i]$ such that $|S|\le k'$, $w(S)=W'$, and for all $j'\le j, S\cap F_{j'}\ne \emptyset$. Since $S\cap F_j\ne \emptyset$, $i\in S$. Then $S\setminus\{i\}\subseteq[i-1]$, $|S\setminus\{i\}|\le k'-1$, $w(S\setminus\{i\})=W'-w((i))$, and for all $j'\le j-1, (S\setminus\{i\})\cap F_{j'}\ne \emptyset$. Therefore, by induction hypothesis, $\mathsf{HS}[i-1,k'-1,W'-w(i),1]=1$ and hence by the recurrence definition $\mathsf{HS}[i,k',W',1]$ is set to 1.
    \end{itemize}
    \item \textbf{Case 2:} $i\in F_j$ is not the first element of $F_j$ (which means $i-1\in F_j$).

   Similar to the previous case, we first show that the DP state $\mathsf{HS}[i,k',W',0]$ is set to 1 if and only if there exists a set $S\subseteq [i]$ such that $|S|\le k'$, $w(S)=W'$, $S\cap F_j=\emptyset$, and for all $j'< j$, $S\cap F_{j'}\ne\emptyset$. Then, we show that $\mathsf{HS}[i,k',W',1]$ is to 1 if and only if there exists a set $S\subseteq [i]$ such that $|S|\le k'$, $w(S)=W'$, and for all $j'\le j$, $S\cap F_{j'}\ne\emptyset$.
\begin{itemize}
    \item Let $\mathsf{HS}[i,k',W',0]$ is set to 1, then by recurrence definition $\mathsf{HS}[i-1,k',W',0]=1$. Now by induction hypothesis $\mathsf{HS}[i-1,k',W',0]=1$ means that there exists a set $S\subseteq[i-1]$ such that $|S|\le k'$, $w(S)=W'$, $S\cap F_j=\emptyset$ and for all $j'< j$, $S\cap F_{j'}\ne \emptyset$. The same set $S\subseteq[i-1]\subseteq[i]$ is the required set.

    Conversely, let there exists a set $S\subseteq[i]$ such that $|S|\le k'$, $w(S)=W'$, $S\cap F_j=\emptyset$, and for all $j'<j$, $S\cap F_{j'}\ne\emptyset$. Since $S\cap F_j=\emptyset$, $i\notin S$ and hence $S\subseteq[i-1]$ such that $|S|\le k'$, $w(S)=W'$, $S\cap F_j=\emptyset$, and for all $j'<j$, $S\cap F_{j'}\ne \emptyset$. Therefore, by induction hypothesis, $\mathsf{HS}[i-1,k',W',0]=1$ and hence, by the recurrence relation $\mathsf{HS}[i,k',W',0]$ is set to 1.

    \item Let $\mathsf{HS}[i,k',W',1]$ is set to 1, then by the recurrence relation, either of the three $\mathsf{HS}[i-1,k'-1,W'-w(i),0]$, or $\mathsf{HS}[i-1,k'-1,W'-w(i),1]$, or $\mathsf{HS}[i-1,k',W',1]$ is 1.

    \begin{itemize}
        \item \textbf{Case (i)} If $\mathsf{HS}[i-1,k'-1,W'-w(i),0]=1$, then, by induction hypothesis, there exists $S\subseteq[i-1]$ with $|S|\le k'-1$, $w(S)=W'-w(i)$, $S\cap F_j=\emptyset$, and for all $j'<j$, $S\cap F_{j'}\ne \emptyset$. Then the set $S\cup\{i\}\subseteq[i]$ with $|S\cup\{i\}|\le k'$, $w(S\cup\{i\})=W'$, and for all $j'\le j$, $S\cap F_{j'}\ne \emptyset$ serves as the required set.

        \item \textbf{Case (ii)} If $\mathsf{HS}[i-1,k'-1,W'-w(i),1]=1$, then, by induction hypothesis, there exists a set $S\subseteq[i-1]$ such that $|S|\le k'-1$, $w(S)=W'-w(i)$, and for all $j'\le j$, $S\cap F_{j'}\ne\emptyset$. Then the set $S\cup\{i\}\subseteq[i]$ with $|S\cup\{i\}|\le k'$, $w(S\cup\{i\})=W'$, and for all $j'\le j$, $S\cap F_{j'}\ne \emptyset$ serves as the required set in this case too.

        \item \textbf{Case (iii)}  If $\mathsf{HS}[i-1,k',W',1]=1$, then, by induction hypothesis, there exists a set $S\subseteq[i-1]$ such that $|S|\le k'$, $w(S)=W'$, and for all $j'\le j$, $S\cap F_{j'}\ne\emptyset$. Since $S\subseteq[i]$, $S$ is the required set.

    \end{itemize}

  Conversely, suppose that there exists a set $S\subseteq [i]$ such that $|S|\le k'$, $w(S)=W'$, and for all $j'\le j$, $S\cap F_{j'}\ne\emptyset$.

    \begin{itemize}
        \item \textbf{Case (i)} If $S\cap F_j=\{i\}$, then $S\setminus\{i\}\subseteq[i-1]$ is such that $|S\setminus\{i\}|\le k'-1$, $w(S\setminus\{i\})=W'-w(i)$, $(S\setminus\{i\})\cap F_j=\emptyset$, and for all $j'< j$, $(S\setminus\{i\})\cap F_{j'}\ne \emptyset$. Then, by induction hypothesis, $\mathsf{HS}[i-1,k'-1,W'-w(i),0]=1$ and hence, by the recurrence, $\mathsf{HS}[i,k',W',1]$ is set to 1.

        \item \textbf{Case (ii)} If $|S\cap F_j|\ge 2$ and $i\in S$, then $S\setminus\{i\}\subseteq [i-1]$ is such that $|S\setminus\{i\}|\le k'-1$, $w(S\setminus\{i\})=W'-w(i)$, and for all $j'\le j$, $(S\setminus\{i\})\cap F_{j'}\ne \emptyset$. Then, by the induction hypothesis, $\mathsf{HS}[i-1,k'-1,W'-w(i),1]=1$ and hence, by the recurrence, $\mathsf{HS}[i,k',W',1]$ is set to 1.

        \item \textbf{Case (iii)} If $i\notin S$, then $S\subseteq[i-1]$ is such that $|S|\le k'$, $w(S)=W'$, and for all $j'\le j$, $S\cap F_{j'}\ne \emptyset$. Then, by induction hypothesis, $\mathsf{HS}[i-1,k',W',1]=1$ and hence, by the recurrence, $\mathsf{HS}[i,k',W',1]$ is set to 1.

    \end{itemize}

\end{itemize}
\end{itemize}
The final state requires every set in $\mathcal{F}$ to have been hit.
When $F_{m+1}\neq\emptyset$, either value of the last-block indicator is
accepted because $F_{m+1}$ is optional. Thus, the dynamic program
returns $1$ exactly when the corresponding leaf instance of ADEWFVS is
a Yes-instance. The table has $\Oh((n+1)(k+1)(W+1))$ entries, each of which is
computed in constant time.
This completes the proof of the lemma.
\end{proof}

\section{Running time for the deterministic algorithm of \ewfvs}\label{app:det-fvs-runtime}
We analyze the running time using the measure $\mu(I) = k - |\mathcal{F}| + \gamma(G[X])$, where $\gamma(G[X])$ denotes the number of connected components of $G[X]$.

\medskip
\noindent
\textbf{Reduction rules.}
\Cref{red:degreeone,red:degreetwo} do not change
$k$ or $|\mathcal{F}|$, nor do they increase $\gamma(G[X])$. Hence, $\mu(I)$ does not increase.
 \Cref{red:cycle} increases $|\mathcal{F}|$ by one
while leaving $k$ and $\gamma(G[X])$ unchanged,
and thus decreases $\mu(I)$ by exactly one.

\medskip
\noindent
\textbf{Branching rules.}
We show that in every branch of each branching rule, the measure decreases by at least one.
\begin{itemize}

\item
\Cref{br:degreeatmostone}.
One branch increases $|\mathcal{F}|$ by one.
In the other branch, the addition of $u$ to $X$ merges at least two connected
components of $G[X]$, reducing $\gamma(G[X])$ by at least one.
Hence, the branching vector is $(1,1)$.

\item
\Cref{br:degreetwoparent} (Case 1).
Each branch increases $|\mathcal{F}|$ by one.
Branching vector: $(1,1)$.

\item
\Cref{br:degreetwoparent} (Case 2).
Two branches increase $|\mathcal{F}|$ by one.
In the third branch, adding $u$ and $p(u)$ to $X$ decreases
$\gamma(G[X])$ by at least one.
Branching vector: $(1,1,1)$.

\item
\Cref{br:star} (Case 1).
Each of the three branches increases $|\mathcal{F}|$ by one.
Branching vector: $(1,1,1)$.

\item
\Cref{br:star} (Case 2).
Three branches increase $|\mathcal{F}|$ by one.
In the fourth branch, adding $u_1,u_2,u$ to $X$ decreases
$\gamma(G[X])$ by at least one.
Branching vector: $(1,1,1,1)$.
\end{itemize}

Thus, in every branch the measure decreases by at least one.
The worst branching vector is $(1,1,1,1)$,
and therefore the search tree has size at most
$\mathcal{O}^\star(4^{\mu(I)})$.
Since initially $|\mathcal{F}| \ge 0$ and
$\gamma(G[X]) \le |X| \le k$, we have
$\mu(I) \le k + k = 2k$.
Therefore, the running time is bounded by $\mathcal{O}^\star(4^{2k}) = \mathcal{O}^\star(16^k)$ and hence, by \Cref{lem:ewfvsiterate}, \ewfvs can be solved in time $\mathcal{O}^\star(17^k)$.

\section{A Randomized Algorithm for \ewfvs}\label{app:randomewfvs}
In this section, we give a randomized algorithm for \textsc{EWFVS} with constant success probability and
running time $\mathcal{O}^\star(8^k)$, extending the classical randomized $\mathcal{O}^\star(4^k)$ approach
for \textsc{FVS}~\cite{DBLP:journals/jair/BeckerBG00,DBLP:books/sp/CyganFKLMPPS15} to the exact-weight
setting. The algorithm repeatedly samples edges and their endpoints, guided by a structural property of
optimal solutions. We first introduce an annotated version of \textsc{EWFVS} (as in
\Cref{sec:deterministicfvs}) for the same reasons as in the deterministic algorithm.

Before defining the problem statement, we first introduce some notions. Let $I_f=(G,w,k,W)$ be an instance of EWFVS. Let $U$ be a set, $w':U\rightarrow\mathbb{N}$ is a weight function, $L:V(G)\rightarrow 2^U$ is a function, and $\F\subseteq 2^U$. Let $(U,w',L,\F)$ be a tuple as defined above. We say that $I_f$ and $(U,w',L,\F)$ are \emph{compatible} if
\begin{description}
    \item[P1.] $V(G)\subseteq U$,
    \item[P2.] $w(v)=w'(v)$ for all $v\in V(G)$,
    \item[P3.] $L(u)\cap L(v)=\emptyset$ for all distinct $u,v\in V(G)$,
    \item[P4.] $F\cap F'=\emptyset$ for all distinct $F,F'\in \F$,
    \item[P5.] $L(u)\cap F=\emptyset$ for all pair $u\in V(G)$ and $F\in\F$.
\end{description}

We now define the problem statement of \aewfvs.
\begin{tcolorbox}[enhanced,title={\color{black} {\textsc{Annotated Exact Weight Feedback Vertex Set} (\af)}}, colback=white, boxrule=0.5pt,
	attach boxed title to top left={xshift=2.2mm, yshift*=-2.5mm},
	boxed title style={size=small,frame hidden,colback=white}]
	\textbf{Input:} An instance $I_f=(G,w,k,W)$ of EWFVS, a set $U$, a weight function $w':U\rightarrow\mathbb{N}$, a function $L:V(G)\rightarrow 2^U$, and $\F\subseteq 2^U$ such that $I_f$ and $(U,w',L,\F)$ are compatible.\\
    \textbf{Parameter:} \(k\).\\
	\textbf{Question:} Does there exist a tuple $(S,S')$ such that $S\subseteq V(G)$ is a feedback vertex set of $G$ and $S'\subseteq U$ is such that $|S'|\le k$, $w'(S')=W$, $S'\cap L(s)\ne\emptyset$ for all $s\in S$, and $S'\cap F\ne\emptyset$ for all $F\in\F$?
\end{tcolorbox}
We now construct a special instance $I$ of \af from an instance $I_f$ of EWFVS. Let $I_f=(G,w,k,W)$ be an instance of EWFVS. Fix $U=V(G)$, and $w'(v)=w(v)$ for all $v\in U$ globally, i.e.,  if the graph $G$ (and hence $V(G)$) is updated to some graph $G'$, the definition of $U,w'$ will still correspond to the graph $G$ of the initial instance $I_f$ and not the graph $G'$, which is not the initial input graph $G$. We set $L(v)=\{v\}$ for all $v\in V(G)$ and $\F=\emptyset$.  Let $(I_f,U,w',L,\F)$ be the resulting instance of \af for which we will apply our algorithm, which includes a few reduction rules similar to those in \Cref{sec:deterministicfvs} and the dynamic programming algorithm in \Cref{lem:hittingsubsetsum}.

We now show the equivalence of the two instances $I_f$ of EWFVS and $I$ of \af as defined above.
\begin{lemma}\label{lem:randomfvs annotated equi}
    $I_f$ is a \yes instance of \ewfvs if and only if $I$ is a \yes instance of \aewfvs.
\end{lemma}
\begin{proof}
       Let $I_f=(G,w,k,W)$ be a \yes instance of EWFVS, i.e., there exists a feedback vertex set $S\subseteq V(G)$ of $G$ such that $|S|\le k$ and $w(S)=W$. The tuple $(S,S)$ is a solution to \af because $S\cap L(s)= S\cap \{s\}=\{s\}\ne\emptyset$ for all $s\in S$ and $\F=\emptyset$.

    Conversely, let $(I_f,U,w',L,\F)$ is a \yes instance of \af, i.e., there exists a tuple $(S,S')$, where $S\subseteq V(G)$ is a feedback vertex set of $G$ and $S'\subseteq U$ is such that $|S'|\le k$, $w'(S')=W$, $S'\cap L(s)\ne\emptyset$ for all $s\in S$, and $S'\cap\F\ne\emptyset$ for all $F\in\F$.  Here $U=V(G)$ and $L(x)=\{x\}$ for all $x\in V(G)$. Therefore, $S'\cap L(s)=S'\cap \{s\}\ne\emptyset$ means $S\subseteq S'$ and hence $S'\subseteq V(G)$ is a feedback vertex set of $G$ of size at most $k$ and weight $W$. Therefore, $I_f$ is a \yes instance of EWFVS.
\end{proof}
\begin{redrule}\label{red:randomfvs1}
    Let $I=(I_f,U,w',L,\F)$ be an instance of \af, where $I_f=(G,w,k,W)$ is an instance of EWFVS. If there exists a vertex $v\in V(G)$ such that $\text{deg}_{G}(v)\le 1$, return the instance $(I_f',U,w',L',\F)$, where $I_f'=(G-v,w,k,W)$ and $L'$ is the restriction of $L$ to $V(G-v)$.
\end{redrule}
The proof of the safeness of \Cref{red:randomfvs1} lies along the lines of the proof of the safeness of \Cref{red:degreeone} in \Cref{sec:deterministicfvs}. So we omit the proof of \Cref{lem:red:randomfvs1} here.
\begin{lemma}\label{lem:red:randomfvs1}
    \Cref{red:randomfvs1} is safe.
\end{lemma}
\begin{redrule}\label{red:randomfvs2}
    Let $I=(I_f,U,w',L,\F)$ be an instance of \af, where $I_f=(G,w,k,W)$. Let $uv$ and $vv'$ be the two edges incident with $v$, where
$\deg_G(u)=\deg_G(v)=2$ and possibly $u=v'$. Delete $v$ and add the edge $uv'$ even if it was already present. Let $G'$ be the
graph obtained. Also, update $L$ to $L'$, where $L':V(G') \rightarrow 2^U$ is such that $L'(x)=L(x)$ for all $x\in V(G')\setminus \{u\}$ and $L'(u) \coloneqq L(u)\cup L(v)$. The resulting instance is  $I'=(I_f',U,w',L',\F)$, where $I_f'=(G',w,k,W)$.
\end{redrule}
\begin{lemma}
\label{lem:red:randomfvs2}
\Cref{red:randomfvs2} is safe.
\end{lemma}
\begin{proof}
$I'$ is an instance of \af, i.e., $I_f'$ and $(U,w',L',\F)$ are compatible using similar arguments done in \Cref{lem:red:degreetwo}.

Now, we will show the forward direction of the equivalence of $I$ and $I'$. Let $I$ be a \yes instance of \af, i.e., there exists a tuple $(S,S')$ such that $S \subseteq V(G)$ is a feedback vertex set of $G$, and $S' \subseteq U$ such that $|S'|\le k$, $w'(S')=W$, $S'\cap L(s)\ne \emptyset$ for all $s\in S$, and $S'\cap F\ne\emptyset$ for all $F\in\F$. If $v\in S$, then $\hat{S}=(S\setminus \{v\})\cup\{u\}\subseteq V(G')$ is a feedback vertex set of $G'$ because $G'-\hat{S}$ is a subgraph of $G-S$ and hence it is acyclic. Also $S'\cap L(v)\ne \emptyset$, therefore $S'\cap L'(u)=S'\cap (L(u)\cup L(v))\ne \emptyset$. Hence, $(\hat{S},S')$ is a solution to the instance $I'$ of \af. Now, suppose that $v\notin S$. We claim that $G'-S$ is acyclic.
Suppose otherwise that $G'-S$ contains a cycle $C$. If $C$ does not
contain the newly added edge $uv'$, then $C$ is also a cycle in $G-S$,
a contradiction. Otherwise, replacing the newly added edge $uv'$ in $C$ by the two
edges $uv$ and $vv'$ yields a cycle in $G-S$, again a contradiction.
Hence, the same tuple $(S,S')$ is a solution to $I'$.

Conversely, let $I'$ be a \yes instance of AEWFVS, i.e., there exists a tuple $(S,S')$ such that $S \subseteq V(G')$ is a feedback vertex set of $G'$, and $S' \subseteq U$ such that $|S'|\le k$, $w'(S')=W$, $S'\cap L'(s)\ne \emptyset$ for all $s\in S$, and $S'\cap F\ne\emptyset$ for all $F\in\F$.
\begin{itemize}
    \item If $u\in S$, then $S'\cap(L(u)\cup L(v))=S'\cap L'(u)\ne\emptyset$. Let $S'\cap L(u)\ne\emptyset$. In this case, we show that $S$ is a feedback vertex set of $G$ and hence $(S,S')$ is a solution to the instance $I$ of \af. $S$ is a feedback vertex set of $G$ because if there is a cycle $C$ in $G-S$, then $C$ does not contain $v$ because $\deg_{G-S}(v)\leq 1$ (because $u\notin V(G-S)$), and hence $C$ is a cycle in $G'-S$ as well which is a contradiction to the fact that $S$ is a feedback vertex set of $G'$. Now let us suppose that $S'\cap L(u)=\emptyset$, then $S'\cap L(v)\ne\emptyset$ because $S'\cap (L(u)\cup L(v))\ne\emptyset$. Then $\hat{S}=(S\setminus \{u\})\cup\{v\}$ is a feedback vertex set of $G$ by a similar argument as above. Hence $(\hat{S},S')$ is a solution to the instance $I$ of \af.
    \item If $u\notin S$, then we claim that $(S,S')$ is a solution to $I$.
Suppose that $G-S$ contains a cycle $C$. If $C$ does not contain $v$,
then $C$ is also a cycle in $G'-S$, a contradiction. Otherwise, since $\deg_G(v)=2$, the cycle $C$ contains the two edges
$uv$ and $vv'$. Replacing these edges by the newly added edge $uv'$ yields
a cycle in $G'-S$, again a contradiction. Hence, $S$ is a feedback vertex set of $G$, and
$(S,S')$ is a solution to $I$.
\end{itemize}
\end{proof}
We now state some properties of the instance $I$ of \af if Reduction Rules \ref{red:randomfvs1} and \ref{red:randomfvs2} do not apply to it. The proof of this lemma follows along the lines of the proof of \Cref{lem:rrdone}, so we omit the proof.
\begin{lemma}\label{lem:noredruleapplyrandom}
    Let $I=(I_f,U,w',L,\F)$ be an instance of \af, where $I_f=(G,w,k,W)$ such that \Cref{red:randomfvs1} and \ref{red:randomfvs2} does not apply. Then
    \begin{enumerate}
        \item $\delta(G)\ge 2$ and
        \item there is no edge $uv\in E(G)$ with $u\neq v$ and $\deg_G(u)=\deg_G(v)=2$.
    \end{enumerate}
\end{lemma}

We now proceed to give the algorithm description.

\textbf{Algorithm Description:} Given an instance $I_f=(G,w,k,W)$ of EWFVS, we first construct an instance $I=(I_f,U,w',L,\F)$ of \af as defined above. While $G$ is not acyclic, we proceed as follows. We first apply \Cref{red:randomfvs1} and \ref{red:randomfvs2} exhaustively on $I$. If the resulting graph $G$ is acyclic, we
terminate the loop. Otherwise, pick an edge $uv\in E(G)$ uniformly at random,
followed by picking one of its endpoints, say $u$, uniformly at random. Delete
$u$ from $G$ and add $L(u)$ to $\mathcal F$. More precisely, let
\[
I'=(I_f',U,w',L',\mathcal F\cup\{L(u)\}),
\]
where $I_f'=(G-u,w,k,W)$ and $L'$ is the restriction of $L$ to
$V(G-u)$. We then replace $I$ by $I'$. If $|\mathcal F|>k$, we report failure for
the current randomized run; otherwise, we continue. Finally, we have an instance $I=(I_f,U,w',L,\F)$ of \af, where $I_f=(G,w,k,W)$ such that $G$ is acyclic and a family of sets $\F$ such that $F_i\cap F_j=\emptyset$.
At this point, $G$ is acyclic and $|\mathcal F|\leq k$. It remains to find a set $S'\subseteq U$ such that
$|S'|\leq k$, $w'(S')=W$, and
$S'\cap F\neq\emptyset$ for every $F\in\mathcal F$.

We first observe that the randomized deletion step is sound. Let $I'=(I_f',U,w',L',\mathcal F\cup\{L(u)\})$
be obtained from an instance
$I=(I_f,U,w',L,\mathcal F)$ by deleting $u$ from $G$ and adding $L(u)$ to $\mathcal F$.

If $I'$ is a \yes instance with solution $(S,S')$, then
$(S\cup\{u\},S')$ is a solution to $I$. Indeed,
$G-(S\cup\{u\})=(G-u)-S$ is acyclic and $S'$ intersects
$L(u)$ because $L(u)\in\mathcal F\cup\{L(u)\}$.

Conversely, if $I$ has a solution $(S,S')$ with $u\in S$, then
$(S\setminus\{u\},S')$ is a solution to $I'$. Indeed,
$(G-u)-(S\setminus\{u\})=G-S$ is acyclic and $S'$ intersects
$L(u)$ since $u\in S$.
\begin{lemma}
    \label{lem:8k}
    There exists a polynomial-time randomized algorithm that, given an instance $(G,w,k,W)$ of \ewfvs, either reports failure or finds a feedback vertex set of size at most $k$ and weight $W$ in $G$. Moreover, on a \textnormal{\yes} instance, the algorithm returns a solution with probability at least $8^{-k}$.
\end{lemma}
\begin{proof}
Let $I_f=(G,w,k,W)$ be an instance of EWFVS. We can construct the instance $I=(I_f,U,w',L,\F)$ of \af in time polynomial in $|I_f|$. By \Cref{lem:randomfvs annotated equi}, $I_f$ is a \yes instance if and only if $I$ is a \yes instance. We proceed now with the following claim.
\begin{claim}\label{cl:edgesfraction}
    Let $I=(I_f,U,w',L,\F)$ be an instance of \af where \Cref{red:randomfvs1} and \ref{red:randomfvs2} do not apply, where $I_f=(G,w,k,W)$ is an instance of EWFVS. Let $(S,S')$ be a solution to the instance $I$ of \af and $S\cap V(G)=\hat{S}$. Then $$|E(\hat{S})|\ge \frac{1}{4}\cdot|E(G)|,$$ where $E(\hat{S})$ denotes the set of edges incident to a vertex in $\hat{S}$.
\end{claim}
\begin{proof}
Since \Cref{red:randomfvs1} is not applicable, $\delta(G)\geq 2$.
Moreover, since $G'=G-\widehat{S}$ is a forest, it contains no loops.
Thus, by \Cref{lem:noredruleapplyrandom}, no edge of $G'$ joins two vertices that both have
degree $2$ in $G$. Let
\[
I_0=\{v\in V(G')\mid \deg_{G'}(v)=0\},
\]
and let $d=|I_0|$. Let $\mathcal{L}$ denote the set of leaves of $G'$. We partition $\mathcal{L}$ into two subsets:
\[
\mathcal{L}_2 = \{v \in V(G') \mid \deg_{G'}(v)=1 \text{ and } \deg_{G}(v)=2\},\text{ and }
\]
\[
\mathcal{L}_{\ge 3} = \{v \in V(G') \mid \deg_{G'}(v)=1 \text{ and } \deg_{G}(v)\ge 3\}.
\]
Next, define the following subsets of internal vertices:
\[
\mathcal{I}_{\ge 3} = \{v \in V(G') \mid \deg_{G'}(v)\ge 3\},
\]
\[
\mathcal{I}_2 = \{v \in V(G') \mid \deg_{G'}(v)=2 \text{ and } \deg_{G}(v)=2\}, \text{ and }
\]
\[
\mathcal{I}'_2 = \{v \in V(G') \mid \deg_{G'}(v)=2 \text{ and } \deg_{G}(v)\ge 3\}.
\]
Let $a = |\mathcal{L}_2|$, $b = |\mathcal{L}_{\ge 3}|$, and $c = |\mathcal{I}'_2|$. By the Handshaking Lemma applied to each tree in $G'$, we obtain
\[
|\mathcal{I}_{\ge 3}| \le a + b.
\]
Root each nontrivial tree of $G'$ at an arbitrary leaf. For every
$v\in I_2$, let $u$ be the child of $v$ in this rooted tree. Since no edge of $G'$ joins two vertices that both have degree $2$ in $G$,
we have
\[
u\in L_{\geq 3}\cup I_{\geq 3}\cup I'_2.
\]
Moreover, this mapping from $I_2$ to
$L_{\geq 3}\cup I_{\geq 3}\cup I'_2$ is injective, since every vertex has a
unique parent. Therefore,
\[
|I_2|
\leq |L_{\geq 3}|+|I_{\geq 3}|+|I'_2|
\leq b+(a+b)+c.
\]
Finally, we observe that every vertex in $I_0$ has at least two incident
edges whose other endpoint lies in $\widehat S$, since $\delta(G)\geq 2$.
Moreover, every vertex in $L_2$ has at least one such incident edge, every
vertex in $L_{\geq 3}$ has at least two such incident edges, and every vertex
in $I'_2$ has at least one such incident edge. Therefore,
\[
|E(\widehat S)|
\geq 2d+a+2b+c.
\]
Furthermore,
\[
|V(G')|
=d+a+b+|I_{\geq 3}|+|I_2|+c
\leq d+3a+4b+2c.
\]
Hence,
\[
|E(\widehat S)|
\geq \frac{1}{3}|V(G')|
\geq \frac{1}{3}|E(G')|,
\]
where the last inequality follows because $G'$ is a forest. Since
\[
|E(G)|=|E(G')|+|E(\widehat S)|,
\]
we obtain
\[
|E(G)|\leq 4|E(\widehat S)|.
\]
Therefore,
\[
|E(\widehat S)|\geq \frac14|E(G)|.
\]
This completes the proof.
\end{proof}
 Our algorithm returns a vertex by first selecting an edge uniformly at random
and then choosing one of its endpoints uniformly. At this stage,
$\delta(G)\geq 2$, and by \Cref{lem:noredruleapplyrandom}, no non-loop edge joins two vertices of
degree $2$.

By Claim~\ref{cl:edgesfraction}, at least $\frac{1}{4}$ of the edges of $G$ are incident to $S$, where the
tuple $(S,S')$ is a solution to the instance $I$ of \af. Therefore, a uniformly random edge is incident to
$S$ with probability at least $\frac{1}{4}$, and choosing one of its endpoints uniformly at random yields a
vertex in $S$ with probability at least $\frac{1}{8}$.

We argue by induction on $r:=k-|\mathcal F|$ that, for any \yes instance
of AEWFVS, the algorithm succeeds with probability at least $(1/8)^r$.

For the base case, let $r=0$. Then $|\mathcal F|=k$. Since the sets in
$\mathcal F$ are pairwise disjoint and every feasible set $S'\subseteq U$ of
size at most $k$ must intersect every member of $\mathcal F$, $S'$ contains
exactly one element from each member of $\mathcal F$. By compatibility,
$L(s)$ is disjoint from every member of $\mathcal F$ for every $s\in V(G)$.
Hence, if the instance is a Yes instance, its structural solution must satisfy
$S=\emptyset$. Therefore, $G$ is already acyclic, and the algorithm succeeds.

Now let $r>0$. We exhaustively apply \Cref{red:randomfvs1} and \ref{red:randomfvs2}, which are safe
and do not change $|\mathcal F|$. If the resulting graph is acyclic, the
algorithm succeeds. Otherwise, by Claim \ref{cl:edgesfraction}, with probability at least $1/8$,
the sampled vertex $u$ belongs to the structural solution $S$. Conditioned on
this event, after deleting $u$ and adding $L(u)$ to $\mathcal F$, the resulting
instance is a \yes instance with a structural solution $S\setminus\{u\}$, by the
observation above. Moreover, $|\mathcal F|$ increases by one, and hence the
new value of $r$ is $r-1$. By the inductive hypothesis, the algorithm succeeds
from this point with probability at least $(1/8)^{r-1}$. Therefore, the total
success probability is at least
\[
\frac18\cdot\left(\frac18\right)^{r-1}
=\left(\frac18\right)^r.
\]

Initially $\mathcal F=\emptyset$, and hence $r=k$. Therefore, on a \yes
instance, one execution of the algorithm succeeds with probability at least
$8^{-k}$. Together with the safeness of \Cref{red:randomfvs1}, \ref{red:randomfvs2} and the
correctness of the final dynamic program from Lemma~\ref{lem:hittingsubsetsum}, this proves the lemma.
\end{proof}
We next bound the running time of one execution of the randomized algorithm.
In every randomized step, one new set $L(u)$ is added to $\mathcal F$.
Therefore, after at most $k+1$ randomized steps, either the graph becomes
acyclic or $|\mathcal F|>k$, in which case, the current run reports failure.
\Cref{red:randomfvs1,red:randomfvs2} can be applied exhaustively in polynomial time, since
each application decreases the number of vertices. Finally, when the graph
becomes acyclic, the remaining exact-weight hitting-set instance is solved in
polynomial time by Lemma~\ref{lem:hittingsubsetsum}, since $W$ is polynomially bounded. Hence, one
execution of the algorithm takes polynomial time.

By repeating the algorithm in Lemma~\ref{lem:8k} independently $8^k$ times and returning \textsc{YES} if any
run succeeds, we boost the success probability to a constant (e.g.\ at least $1/2$). We thus obtain the
following.

\begin{theorem}
  There exists a randomized algorithm that, given an instance $(G,w,k,W)$ of \ewfvs, runs in time $8^{k} n^{\mathcal{O}(1)}$ and either reports failure or finds a feedback vertex set in $G$ of size at most $k$ and weight $W$. Moreover, on a Yes-instance, the algorithm returns a solution with probability
at least $1/2$.
\end{theorem}

\section{Proof of Claim \ref{claim:reduction1}}
\label{app:claim:reduction1}
\begin{proof}
         Forward direction: if $G$ has a minimal vertex $s$-$t$ cut $C$ of weight $W'$, then $G'$ has an arc $s_{out}$-$t_{in}$ cut $C_{arc}$ of weight $W'$. Every vertex $v \in C$ corresponds to exactly one arc $(v_{in}, v_{out}) \in C_{arc}$ with the same weight. If removing $C$ disconnects $s$ from $t$ in $G$, then every path from $s$ to $t$ in $G$ must pass through at least one vertex in $C$. In $G'$ every path from $s_{out}$ to $t_{in}$ must traverse the internal arcs $(v_{in}, v_{out})$ of the vertices that made up the original path. Since $C$ blocks all $s$-$t$ paths in $G$, the set of arcs $C_{arc}$ will block all corresponding paths in $G'$. Because the mapping is one-to-one and weights are preserved, the cardinality ($k'$) and total weight ($W'$) remain identical.

     For the other direction:
     let $C\subseteq S_{arc}$ be a minimal $s_{out}$-$t_{in}$ arc cut
in $G'$ of cardinality $k'$ and weight $W'$. $C$ must consist exclusively of arcs of $V_{arc}$ (of type $(v_{in}, v_{out})$) as other arcs are $k+1$ parallel arcs.
     Since every arc in $C$ is in $V_{arc}$, we can define our vertex set $C_v$ in $G$ as: $C_v = \{v \in G \mid (v_{in}, v_{out}) \in C\}$.
     By construction, the size and weight of $C_v$ are identical to $C$.
     Suppose $C_v$ is not an $s$-$t$ cut in $G$. Then there is a path $P = (s, v_1, v_2, \dots, t)$. In $G'$, this path translates to: $s_{out} \to (v_{1in} \to v_{1out}) \to (v_{2in} \to v_{2out}) \to \dots \to t_{in}$, because $C$ is an arc cut, it must break this path. Since it cannot break the $v_{iout}$ to $v_{i+1in}$ connection, as there are $k+1$ parallel arcs, it must break one of the $(v_{in}, v_{out})$, in this case, $v$ is in $C_v$. This means every path $P$ in $G$ is blocked by $C_v$, contradicting our assumption. Thus, $C_v$ is a valid vertex cut. By the same path correspondence, a proper subset of the chosen vertices
separates $s$ from $t$ in $G$ if and only if its corresponding split arcs
separate $s_{out}$ from $t_{in}$ in $G'$. Hence the correspondence
preserves inclusion-minimality in both directions.
\end{proof}

\section{Proof of Claim \ref{claim:reduction2}}
\label{app:claim:reduction2}
\begin{proof}
     Fix any $C^*\subseteq E(G'\oplus A)$ and identify it with the
corresponding vertices of $G''$. Each arc gives a distinct vertex
of the same weight. First suppose that $C^*$ is an
$s_{out}$-$t_{in}$ arc cut in $G'\oplus A$. We assume that $C^*$ is not an $s\text{-}t$ cut in $G''$, then there exists a path $P$ from $s$ to $t$ not containing a vertex from $C^*$. By points~1--3 of Reduction~\ref{red:arctovertex}, the internal vertices
of $P$, in order, give a directed walk from $s_{out}$ to $t_{in}$ in
$(G'\oplus A)-C^*$. This walk contains a directed path from $s_{out}$
to $t_{in}$, contradicting that $C^*$ is an arc cut.

    Conversely, suppose that $C^*$ is an $s$-$t$ vertex cut in $G''$. Assume that $C^*$ is not an arc $s_{out}\text{-}t_{in}$ cut, then there exists a path $P$ from $s_{out}$ to $t_{in}$ not containing arcs from $C^*$ in $G'\oplus A$. Then, the vertex set $P'$ in $G''$ which corresponds to arcs in $P$ (point 1, Reduction~\ref{red:arctovertex}), forms internal vertices of an $s\text{-}t$-path in $G''$ due to the construction (points 2 and 3 of Reduction~\ref{red:arctovertex}) not containing any vertex from $C^*$, a contraposition to the assumption. This finishes the proof.
\end{proof}

\section{Proof of \Cref{lemma:directed_flow_aug}}
\begin{proof}
    $G\oplus A$ can be obtained from $G+A$ by replacing arcs with $+\infty$ capacity which corresponds to $A$ with $k+1$ parallel arcs, each with unit weight. Deleting at most $k$ arcs leaves at least one copy of each added arc.
Hence, a minimum cut of size at most $k$ in $G\oplus A$ uses only
original arcs. A set of original arcs separates $s$ from $t$ in
$G\oplus A$ if and only if it does so in $G+A$.
\end{proof}

\section{Proof of \Cref{lemma:dirminstcut}}
Throughout this proof, we assume that $G$ is a
symmetric digraph.
We may assume that the size of the minimum $s$-$t$ cut in $G$ is $k$;
otherwise, we return \no. If $k=0$, we return \yes if and only if $W=0$.
Hence, in the following we assume that $k\geq 1$.

Feige and Mahdian [11] gave a dynamic programming approach for finding small balanced separators in undirected graphs. Banik et al. \cite{DBLP:conf/esa/BanikFG0J024} adapted their method for directed graphs to solve \textsc{independent vertex $s\text{-}t$ cuts}. We adapt this framework to solve \textsc{Directed Constrained Min Exact Weight $s\text{-}t$ Cut} on symmetric digraphs, incorporating the exact weight constraint into the dynamic programming table. We start by recalling the following definitions and results from the above-mentioned papers.

\begin{definition}[\cite{DBLP:conf/esa/BanikFG0J024}]
    A vertex $v$ of $G$ is called critical if every collection of $k$ vertex-disjoint paths from $s$ to $t$ contains $v$. A vertex is non-critical if it is not critical.
\end{definition}

\begin{proposition}[\cite{DBLP:conf/esa/BanikFG0J024}]
\label{lem:criticalvertexandmincut}
   A vertex $v\in V(G)\setminus\{s,t\}$ is critical if and only if there exists a directed vertex $s$-$t$ cut of size $k$ containing $v$.
\end{proposition}

\begin{definition}[\cite{DBLP:conf/esa/BanikFG0J024}]
    A vertex $u$ is said to be non-critically connected to $v$ if and only if there exists a path from $u$ to $v$ where all the internal vertices of the path are non-critical.
\end{definition}

We adapt the following terminologies from \cite{DBLP:conf/stoc/FeigeM06}. Let $P_1, P_2,...,P_k$ be any fixed $k$ vertex-disjoint $s\text{-}t$ paths.  For each $P_i$, let $v_{i,1},\ldots,v_{i,q_i}$ be the sequence of internal critical
vertices of $P_i$, i.e., the internal vertices of $P_i$ that are critical. Let $v_{i,0} = s$ and $v_{i,q_i+1} = t$ for every $i$, here $s$ and $t$ are considered critical vertices. Let $\Pi$ be the set of all the $k$-tuples $a = (a_1,...,a_k)$ where $1\leq a_i \leq q_i$ for every $i$. That is, each $a\in \Pi$ corresponds to one way of selecting one critical vertex from each $P_i$. For every $k$-tuple $a\in \Pi$, we define an induced subgraph
$G[a]$ of $G$ as follows.

\begin{definition}[Prefix Subgraph, \cite{DBLP:conf/esa/BanikFG0J024}]
For an $a\in \Pi$, the induced subgraph $G[a]$ of $G$ is defined as follows:
$V(G[a])\coloneqq$ a critical vertex $v_{i,j}$ is in $G[a]$ if and only if $j \leq a_i$; a non-critical vertex $x$ is in $G[a]$ if and only if all the critical vertices non-critically connected to $x$ are in $G[a]$. The last two layers of $G[a]$ are the set of critical vertices $v_{i,j}$ such that $a_i - 1 \leq j \leq a_i$.
\end{definition}

\begin{lemma}[Decomposition lemma, \cite{DBLP:conf/esa/BanikFG0J024,DBLP:conf/stoc/FeigeM06}]\label{lemma:sequence}

There is a sequence $a^1,....,a^p\in \Pi$ such that:
\begin{enumerate}
    \item  $a^1=(1,1,...,1)$ and $a^p=(q_1,q_2,...,q_k)$;
    \item  for every $h\in[p]\setminus \{1\}$, $a^h - a^{h-1}$ is a vector with exactly one entry equal to one and zero elsewhere;
    \item for every $h\in[p]$, every critical vertex of $G[a^h]$, except possibly the vertices in the last two layers of $G[a^h]$, is not non-critically connected to any critical vertex not in $G[a^h]$.
\end{enumerate}
Moreover, such a sequence can be constructed in polynomial time.
\end{lemma}
Since $G$ is a symmetric digraph, non-critical
connectivity is symmetric. Thus, by Property~3 of
Lemma~\ref{lemma:sequence}, no critical vertex of $G[a^h]$ outside
its last two layers is non-critically connected
to a critical vertex outside $G[a^h]$ in either
direction.

We now define the notion of valid coloring of prefix subgraph $G[a]$.

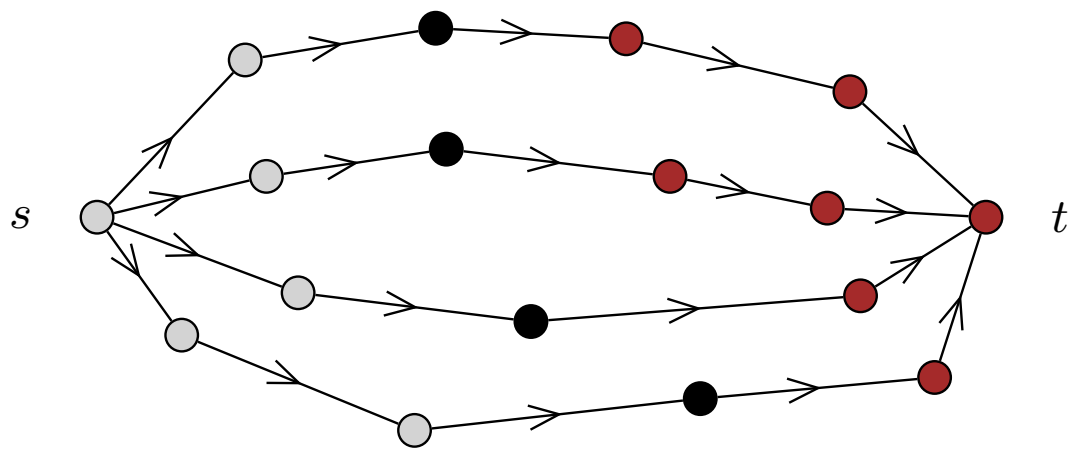
\begin{figure}[t]
    \centering

\begin{tikzpicture}[
    vertex/.style={
        circle,
        draw=black,
        line width=0.45pt,
        minimum size=2.15mm,
        inner sep=0pt
    },
    silver/.style={
        vertex,
        fill=silvernode
    },
    blackv/.style={
        vertex,
        fill=black
    },
    tan/.style={
        vertex,
        fill=tannode
    },
    edge/.style={
        draw=black,
        line width=0.45pt,
        postaction={decorate},
        decoration={
            markings,
            mark=at position 0.52 with {
                \arrow{Straight Barb[length=2.0mm,width=1.6mm]}
            }
        }
    }
]
\node[silver] (s) at (0,0) {};
\node[tan]    (t) at (5.88,0) {};

\node[left=2mm of s] {$s$};
\node[right=2mm of t] {$t$};

\node[silver] (a1) at (0.98, 1.04) {};
\node[blackv] (a2) at (2.24, 1.25) {};
\node[tan]    (a3) at (3.50, 1.18) {};
\node[tan]    (a4) at (4.98, 0.83) {};

\node[silver] (b1) at (1.12, 0.27) {};
\node[blackv] (b2) at (2.31, 0.45) {};
\node[tan]    (b3) at (3.79, 0.27) {};
\node[tan]    (b4) at (4.83, 0.06) {};

\node[silver] (c1) at (1.33,-0.50) {};
\node[blackv] (c2) at (2.87,-0.69) {};
\node[tan]    (c3) at (5.05,-0.52) {};

\node[silver] (d1) at (0.56,-0.78) {};
\node[silver] (d2) at (2.10,-1.41) {};
\node[blackv] (d3) at (3.99,-1.20) {};
\node[tan]    (d4) at (5.54,-1.06) {};

\draw[edge] (s)  -- (a1);
\draw[edge] (a1) -- (a2);
\draw[edge] (a2) -- (a3);
\draw[edge] (a3) -- (a4);
\draw[edge] (a4) -- (t);

\draw[edge] (s)  -- (b1);
\draw[edge] (b1) -- (b2);
\draw[edge] (b2) -- (b3);
\draw[edge] (b3) -- (b4);
\draw[edge] (b4) -- (t);

\draw[edge] (s)  -- (c1);
\draw[edge] (c1) -- (c2);
\draw[edge] (c2) -- (c3);
\draw[edge] (c3) -- (t);

\draw[edge] (s)  -- (d1);
\draw[edge] (d1) -- (d2);
\draw[edge] (d2) -- (d3);
\draw[edge] (d3) -- (d4);
\draw[edge] (d4) -- (t);

\end{tikzpicture}

    \caption{An illustration of a valid coloring of the critical vertices.
    Silver vertices occur before the selected black vertex on each path,
    while tan vertices occur after it.}
    \label{fig:valid-coloring}
\end{figure}

\begin{definition}[Valid Coloring, Adapted from \cite{DBLP:conf/esa/BanikFG0J024,DBLP:conf/stoc/FeigeM06}]\label{def:coloring}
A valid coloring of a prefix subgraph $G[a]$ is a partial coloring of the vertices of $G[a]$ with colors silver (S), tan (T), and black (B) such that:
\begin{enumerate}
    \item (Black vertices) For every $i$, there is at most one vertex of $G[a]$ on $P_i$ that is colored black; furthermore, only vertices that belong to $Z$ can be colored black, and $s$ and $t$ cannot be colored black.
    \item (Silver and tan vertices) For every $i$, and $j\leq a_i$, if there is no $j'\leq a_i$ such that $v_{i,j'}$ is colored black, then $v_{i,j}$ must be colored silver; if there is such a $j'$ that $v_{i,j'}$ is black, then $v_{i,j}$ must be colored silver for $j<j'$, and $v_{i,j}$ must be colored tan for $j>j'$.
    \item No silver (S) critical vertex is non-critically connected to a tan (T) critical vertex.
    \item Every non-critical vertex that is non-critically connected from a silver critical vertex should be colored silver. Every non-critical vertex that is non-critically connected to a tan critical vertex should be colored tan. Otherwise, the non-critical vertex should remain uncolored.
\end{enumerate}
In the above definition, non-critical connectivity
is always considered in the original graph $G$,
rather than in the prefix subgraph $G[a]$.
Furthermore, $s$ must be colored silver in every
valid coloring of a prefix subgraph.
See \Cref{fig:valid-coloring} for a valid coloring on critical vertices.
\end{definition}

We say that a partial coloring of $G$ is valid if it satisfies the same
four properties, where Property~2 is applied to all
$v_{i,j}$, $0\leq j\leq q_i+1$, for every $i\in[k]$.

\begin{claim}[Similar to \cite{DBLP:conf/esa/BanikFG0J024, DBLP:conf/stoc/FeigeM06}]\label{claim:validcoloring}
    There exists a valid coloring of $G$ that colors $s$ as silver ($S$) and $t$ as tan ($T$) with a total weight of black vertices $W$ if and only if there exists a minimum $s\text{-}t$ cut $C\subseteq Z$ such that $|C|=k$ and weight $w(C)= W$ in $G$.
\end{claim}
\begin{proof}
The proof is along the lines of the one in the full version of \cite{DBLP:conf/esa/BanikFG0J024}. For the forward direction, let $\mathbb{B}$ denote the set of black
vertices. By Property~1, $\mathbb{B}\subseteq Z$. Moreover, by
Property~4, no non-critical vertex is colored black. Hence, every
vertex of $\mathbb{B}$ is critical and therefore lies on one of
$P_1,\ldots,P_k$. Since Property~1 allows at most one black vertex on
each $P_i$, we have $|\mathbb{B}|\leq k$. On the other hand, since $s$ is colored silver and $t$
is colored tan, Properties~2 and~3 imply that every path $P_i$ must contain
a black vertex. Therefore, each $P_i$ contains exactly one black vertex, and
consequently $|\mathbb{B}|=k$. Moreover, by assumption, $w(\mathbb{B})=W$.
Suppose, for contradiction, that $\mathbb{B}$ is not an $s$-$t$ vertex cut.
Then there exists an $s$-$t$ path $P$ containing no black vertex. Hence,
every critical vertex on $P$ is colored either silver or tan. Since $s$ is
colored silver and $t$ is colored tan, while traversing $P$ from $s$ to $t$,
there must be two consecutive critical vertices $u$ and $v$ such that $u$ is
colored silver and $v$ is colored tan. The internal vertices of the $u$-$v$
subpath are non-critical, and hence $u$ is non-critically-connected to $v$.
This contradicts Property~3 of a valid coloring. Therefore, $\mathbb{B}$ is
an $s$-$t$ vertex cut. Since $\lambda_G(s,t)=k$ and $|B|=k$, the set $B$ is a minimum
$s$-$t$ cut.

    For the reverse direction, suppose that $C\subseteq Z$ is a minimum
$s$-$t$ cut such that $|C|=k$ and $w(C)=W$. Since
$P_1,\ldots,P_k$ are $k$ vertex-disjoint $s$-$t$ paths, every $P_i$
must contain a vertex of $C$. Moreover, as $|C|=k$, each $P_i$
contains exactly one vertex of $C$. Every vertex of $C$ is critical,
since $C$ itself is a minimum $s$-$t$ cut of size $k$ (by \Cref{lem:criticalvertexandmincut}).

We color all vertices of $C$ black, $s$ silver, and $t$ tan. For each
path $P_i$, all critical vertices appearing before the unique black
vertex are colored silver, while all critical vertices appearing after
it are colored tan. The non-critical vertices are colored according to Property~4 of a valid
coloring. Note that no non-critical vertex can be simultaneously
non-critically connected from a silver critical vertex and
non-critically connected to a tan critical vertex. Otherwise, by
concatenating the corresponding paths, a silver critical vertex would be
non-critically connected to a tan critical vertex, contradicting
Property~3, which we prove independently below.

It remains to verify Property~3. Suppose that a silver critical vertex
is non-critically connected to a tan critical vertex. Then, together
with the corresponding subpaths of the paths $P_i$, this would yield an
$s$-$t$ path avoiding $C$, contradicting the fact that $C$ is an
$s$-$t$ cut. Hence, the resulting coloring is valid. Finally, since the
black vertices are precisely the vertices of $C$, their total weight is
$w(C)=W$.
\end{proof}

The algorithm starts by invoking Lemma \ref{lemma:sequence} and constructs a sequence $a^1,....,a^p$. We use this sequence for the dynamic programming. Following \cite{DBLP:conf/esa/BanikFG0J024, DBLP:conf/stoc/FeigeM06}, we define a memory table
$M$, with entries $M(j,y,l)$, where $j\in[p]$, $l\in\{0,\ldots,W\}$,
and $y$ is a coloring of the vertices in the last two layers of $G[a^j]$
with colors from $\{S,T,B\}$. The entry $M(j,y,l)$ is $1$ if and only if
there exists a valid coloring of $G[a^j]$ that agrees with $y$ on the last
two layers of $G[a^j]$ and in which the total weight of the black vertices
is exactly $l$. Since the last two layers contain at most $2k$ critical
vertices, there are at most $3^{2k}$ possible choices for $y$. Thus, the
table contains at most $p\cdot 3^{2k}\cdot (W+1)$ entries.

For every $y$ and $l$, the entry $M(1,y,l)$ is
computed by directly checking whether $G[a^1]$
admits a valid coloring agreeing with $y$ whose
black vertices have total weight exactly $l$.
Since all critical vertices of $G[a^1]$ belong
to its last two layers, this can be checked in
polynomial time.

Let $D_j$ denote the set of critical vertices in
the last two layers of $G[a^j]$. Suppose that
$a^{j+1}$ is obtained from $a^j$ by increasing
its $i$-th coordinate by one, and let $v$ be
the newly introduced critical vertex.

For every entry $M(j,y,l)=1$, we consider each
possible color $c\in\{S,T,B\}$ for $v$. We allow
this choice if the following conditions hold:
\begin{enumerate}
    \item If $c=B$, then $v\in Z$.
    \item If the preceding critical vertex
    $v_{i,a_i^j}$ on $P_i$ is colored silver,
    then $c\in\{S,B\}$; otherwise, $c=T$.
    \item Assigning color $c$ to $v$ does not
    create a non-critical connection between
    a silver and a tan critical vertex in
    $D_j\cup\{v\}$.
\end{enumerate}

Let $y'$ be the restriction of the resulting
coloring of $D_j\cup\{v\}$ to $D_{j+1}$.
We set $M(j+1,y',l')=1$, where
\[
l'=
\begin{cases}
l+w(v), & \text{if } c=B,\\
l, & \text{otherwise},
\end{cases}
\]
provided that $l'\leq W$. All entries that are
not set to $1$ are set to $0$.

We prove the correctness of the transition by
induction on $j$. The base case follows from
the initialization.

For soundness, consider a valid coloring of
$G[a^j]$ witnessing $M(j,y,l)=1$. Conditions 1
and 2 ensure that assigning color $c$ to $v$
preserves Properties 1 and 2 of Definition~\ref{def:coloring}.
By Property 3 of Lemma~\ref{lemma:sequence}
and the symmetry of $G$, no critical vertex
of $G[a^j]$ outside $D_j$ is non-critically
connected to $v$ in either direction.
Therefore, Condition 3 suffices to ensure that
Property 3 of Definition~\ref{def:coloring} is preserved.
The non-critical vertices can then be colored
according to Property 4 of Definition~\ref{def:coloring}, since
a conflict in their colors would contradict
Property 3.
Since $v$ is the only newly introduced critical
vertex, the total weight of the black vertices
is exactly $l'$. Hence, the resulting coloring
witnesses $M(j+1,y',l')=1$.

Conversely, consider a valid coloring of
$G[a^{j+1}]$ agreeing with $y'$ and having
total black weight $l'$. Restrict its coloring
of critical vertices to those in $G[a^j]$ and
color the non-critical vertices according to
Property 4 of Definition~\ref{def:coloring}. This gives a valid
coloring of $G[a^j]$, whose corresponding table
entry is $1$ by the induction hypothesis.
Since the original coloring is valid, the color
assigned to $v$ satisfies all three transition
conditions. Hence, the corresponding entry for
$G[a^{j+1}]$ is correctly set to $1$.
This proves that the transition is both sound
and complete.

Finally, we return Yes if and only if there exists
a coloring $y$ such that $M(p,y,W)=1$ and the
following conditions hold:
\begin{enumerate}
    \item For every $i\in[k]$, the vertex
    $v_{i,q_i}$ is colored black or tan.
    \item No silver critical vertex in $D_p$
    is non-critically connected to $t$.
\end{enumerate}
Since $a^p=(q_1,\ldots,q_k)$, the only critical
vertex outside $G[a^p]$ is $t$. The first
condition ensures that each path $P_i$ contains
exactly one black vertex. By Property~3 of
Lemma~\ref{lemma:sequence} and the symmetry of $G$,
no critical vertex of $G[a^p]$ outside $D_p$
is non-critically connected to $t$ in either
direction. Thus, the second condition ensures
that assigning the color tan to $t$ preserves
Property~3 of Definition~\ref{def:coloring}. The remaining
non-critical vertices can be colored according
to Property~4 of Definition~\ref{def:coloring}.
Hence, these two conditions are necessary and
sufficient for extending a valid coloring of
$G[a^p]$ to a valid coloring of $G$ in which
$s$ is silver and $t$ is tan.
By Claim~\ref{claim:validcoloring}, the correctness of the algorithm
follows.

The table has at most $p\cdot 3^{2k}(W+1)$ entries,
and each entry is computed in polynomial time.
Since $p$ is polynomially bounded, the total running
time is $2^{\Oh(k)}(W+1)n^{\Oh(1)}$.
This completes the proof of Lemma~\ref{lemma:dirminstcut}.

\end{document}